# AI-Assisted Software as a Medical Device (SaMD) Development with MAEA

Joshua Owoyemi

ModAstera Inc.

joshua.owoyemi@modastera.com

## Abstract

Developing Software as a Medical Device (SaMD) takes more than training an artificial intelligence (AI) model: teams must preserve which data, decisions and model support a result. We present the Medical AI Engineering Agent (MAEA), a development platform that connects data registration, controlled training and evaluation, model export and deployment, so that the engineering record becomes an outcome of ordinary work by people and AI agents. We define evidence continuity and a reconstruction test, derive eleven design principles from regulatory and reporting guidance, and separate capability maturity from demonstrated use. An October 2026 audit of 57 capabilities found 48 implemented fully or partly, 17 of them demonstrated in use. In a pediatric chest-radiograph project, an external agent used MAEA to train seven candidates and request authorized test evaluations. The traced model reached a ROC AUC of 97.6%, beside a published 96.8% obtained under a different protocol. Tracing it 41 days later recovered its data, splits, configuration, weights, selection and reported figures; the code revision was missing and nine records, including the threshold's derivation, only partly recoverable. The exported, restored and deployed checkpoint stayed byte-identical, yet its predictions differed from validation. In a later BBBC038 segmentation campaign of 255 scored results, an independent AI reader reproduced the reported arithmetic and ranks from retained records, with evidence continuity only partly traceable. An isolated roundtrip of the selected checkpoint reproduced its outputs exactly on three predetermined inputs. These examples support recorded research use, not clinical validation or measured causal benefit. MAEA is a work in progress, with a path toward stronger handoff checks, regulatory documentation and lifecycle monitoring.

## 1. Introduction

A medical AI development program produces software and, where a device claim is pursued, evidence supporting its intended use. The International Medical Device Regulators Forum (IMDRF) clinical-evaluation framework distinguishes clinical association, analytical or technical validation, and clinical validation; building a model does not discharge all three.[2] The practical engineering problem is therefore how to retain the context needed to interpret, review and modify a model, as well as how to train it.

That context is usually spread across clinical exports, annotation systems, dataset manifests, notebooks, experiment trackers and serving services. A handoff becomes an evidence risk when a downstream artifact loses its association with the source material, the permissions, the reference-standard method or the executed configuration. Existing provenance and experiment-management tools already retain important parts of this chain.[18][19][20] What a team building a medical device model still needs is one environment that carries the work from data to deployed model and keeps those associations as it goes.

AI agents sharpen the need. Language-model agents now write and run machine-learning experiments,[25][51] and each run adds states and decisions that have to be kept. MAEA is our answer to that need. This paper describes the platform, the principles behind it and recorded research use by external AI agents in classification and development-only segmentation. Later reconstruction and handoff assessments show what those workflows preserve and how artifact identity can be separated from behavioral continuity.

## 1.1 Why MAEA, and what follows from it

Medical AI development needs an environment in which the controls and the records are part of the work itself. The reasoning starts from the limits of reporting. Reporting guidelines specify what a reader must be told about data, reference standards, splits and models.[13][14] They act on the finished report. Some failures cannot be seen there. A survey of leakage across seventeen scientific fields notes that code may contain errors that are not apparent from reading the papers.[22] Where a failure cannot be detected from the report, the control has to sit in the system that produced the result.

That is the case for MAEA: one environment that runs the work, enforces the boundaries that matter, such as the separation of test data, and keeps the facts a later reviewer will need attached to the artifacts that depend on them, at the time those artifacts are made. The aim is for engineering evidence to be an outcome of ordinary use, reducing dependence on a separate retrospective account. The examples distinguish records actually captured by MAEA from investigator-authored reconstruction and decisions that remain external to it.

We call the resulting property *evidence continuity*: a fact or decision created at one stage remains retrievable, interpretable and associated with the artifacts that depend on it at later stages. The definition gives a practical test. Given a reported artifact, such as a metric or a packaged model, can its supporting records be resolved exactly, and are the missing ones reported as missing? We call this the *reconstruction test*. It underlies Figure 3, and Section 6 applies it first to a historical classification result and then to a frozen segmentation packet. Finding a partial or missing link is an informative reconstruction outcome, not a reason to infer that the absent record existed.

Continuity is distinct from correctness. A well-linked record may document an unsuitable reference standard, an invalid grouping assumption or an inadequately evaluated model. Those questions need their own evidence.

## 1.2 MAEA in brief

MAEA (Medical AI Engineering Agent) is a development platform with a built-in agent. At the source-audited revisions, that agent is designed to take a user's dataset and machine-learning objective, plan and configure a pipeline, run it and report the result through a fixed set of platform tools. This is a source-described capability, distinct from the demonstrated external-agent use below. A person steers it through a web interface and through the agent's input, where instructions and approvals are given.

MAEA can also be used as a tool. An external AI agent can drive the same platform through the Model Context Protocol[62] or through the programming interface: registering data, locking splits, creating and launching pipelines, reading results and requesting evaluations. The controls on data, splits, runs and evaluations apply in both cases.

The research workflows reported here used external agents rather than MAEA's built-in agent. The historical classification project included occasional human intervention through the web interface and agent input. The segmentation example combines actual platform use with external research scripts, followed later by independent packet reconstruction and an investigator-authored isolated handoff. Section 5.4 describes the two agent interfaces; Section 6 keeps their evidence boundaries separate.

### 1.3 Contributions

1. A definition of evidence continuity and a reconstruction test for it.
2. Eleven design principles for a development environment, each traced to the guidance it rests on and to what MAEA provides for it (Section 4, Table 1).
3. A two-axis method for describing a platform's capabilities, which separates how mature a capability is from whether it has been demonstrated in recorded work (Section 5.1, Table 2).
4. A dated capability audit of MAEA using that method (Section 5, Table 3 and Appendix B).
5. Demonstrations on real work: external-agent research use, later reconstruction and handoff assessment. The historical classification example includes a 41-day reconstruction and a live export/restore/deployment outcome with behavioral mismatch (Tables 5 to 9). A later development-only segmentation example adds frozen-packet numerical reconstruction, descriptive evidence-link assessment and a three-probe isolated artifact roundtrip (Tables 10 to 13).

### 1.4 Scope

This paper describes MAEA's design and architecture and reports research demonstrations, not a controlled evaluation. It measures no effect on cost, speed or error rates and makes no claim of clinical benefit, regulatory compliance, competitor superiority or external-cohort generalization. BBBC038 evidence is development-only. Capability statements and counts describe the October 2026 audited revisions; later task-specific observations are not a new capability ledger. Three uses are not demonstrated here: the built-in agent on a multiclass task (BloodMNIST), restoration acceptance for generic binary and single-label multiclass models, and an authenticated end-to-end run on a clean live platform. They are left to future work. Their absence is a limit of the evidence in this paper, not a claim that the product lacks those task types. Clinical judgment and regulatory responsibility stay with people. Limitations are collected in Section 7.

## 2. Background: what the SaMD lifecycle asks of a development environment

MAEA is built for teams whose models are meant to become, or to support, Software as a Medical Device. This section sets out what that setting asks of a development environment. Each subsection ends with what it means for MAEA. The evidence a team can later show is the outcome of meeting those demands during the work.

This section distinguishes applicable law, regulatory recommendations, reporting guidance and the engineering controls proposed in this paper. They are not interchangeable, and the principles in Section 4 are not presented as a universal legal checklist.

## 2.1 Regulatory and guidance context

The legal and guidance account below reflects a check of official sources made in October 2026, with the specific dates stated where recorded. It has not been updated since, except for the status of the pending European Union proposal in Section 2.1, which was rechecked on 11 December 2026. Regulatory texts change, so readers should confirm current versions against primary sources. Present-tense descriptions in this background refer to that check and are not a current legal opinion.

IMDRF's SaMD risk framework relates the significance of the software's information to the healthcare situation or condition, without replacing national classification schemes.[1] Its clinical-evaluation framework links evidence to intended use.[2] The 2025 Good Machine Learning Practice (GMLP) principles address representative data, fit-for-purpose reference standards, training/test independence, evaluation and deployed-model monitoring.[3] They succeed a 2021 statement by the United States Food and Drug Administration (FDA), Health Canada and the Medicines and Healthcare products Regulatory Agency (MHRA), whose fifth principle spoke of reference datasets where the IMDRF text speaks of reference standards.[29] The same three regulators published five guiding principles for predetermined change control plans in 2023.[30]

As checked on 7 October 2026, FDA's *Artificial Intelligence-Enabled Device Software Functions: Lifecycle Management and Marketing Submission Recommendations* remains the January 2025 **draft**, expressly not for implementation and containing non-binding recommendations.[5] At that check, *Marketing Submission Recommendations for a Predetermined Change Control Plan* (PCCP) was **final**: it was first issued on 4 December 2024, and the version then checked is dated 18 August 2025. It recommends describing planned modifications, methods for developing, validating and implementing them, and their impact, for review in a marketing submission.[4] Final guidance is not equivalent to binding legislation or automatic authorization of future changes.

In the European Union (EU), the Medical Devices Regulation (MDR) and In Vitro Diagnostic Medical Devices Regulation (IVDR) establish device-specific clinical or performance-evaluation responsibilities. MDR Article 61 requires the manufacturer to specify and justify the appropriate clinical-evidence level; IVDR Article 56 requires clinical evidence that supports the intended purpose, based on a continuous process of performance evaluation.[6][7] The AI Act can add obligations where its classification conditions apply. Not every medical AI function is automatically high-risk under the product route; the amended Article 6 must be assessed for the particular function and conformity-assessment setting.[8]

Regulation (EU) 2026/1744, the enacted Digital Omnibus on AI, amended the application timetable. Under amended Article 113, Chapter III Sections 1–3, except Article 6(5), apply from **2 December 2027** for the Article 6(2)/Annex III route and **2 August 2028** for the Article 6(1)/Annex I route. These are not commencement dates for the entire Act or every AI obligation.[8][9] The same amendment added Article 2(13). For Article 6(1) systems, specific requirements or obligations in Articles 9 to 15 and 17 to 25 may be limited where the Annex I Section A legislation provides equivalent or higher protection and the overall level of protection is not reduced. The systems concerned and the scope of any limitation are to be specified in delegated acts due by 2 August 2027.[9] The June 2025 frequently asked questions document from the Artificial Intelligence Board (AIB) and Medical Device Coordination Group (MDCG), numbered AIB 2025-1/MDCG 2025-6, discusses the interaction of the device and AI frameworks but is non-binding; its older timetable must not replace the amended legislation.[10]

The Annex I route may itself change. As checked on 11 December 2026, Commission proposal COM(2025) 1023 was awaiting Parliament's position at first reading and had not been adopted; a plenary debate and vote were scheduled for 15 and 16 December 2026.[27][28] Its Article 4 would move the MDR and IVDR from Section A to Section B of Annex I.[27] For products covered by Section B legislation, Article 2(2) applies only a short list of the Act's provisions.[8] If the proposal is adopted in that form, the Article 6(1) analysis above would no longer describe medical devices. This paper describes the law as checked in October 2026 and the proposal's status as checked on 11 December 2026, and does not anticipate the outcome. It makes no device-specific classification or compliance determination.

*For MAEA.* These documents set what a development record must be able to show. Sections 4 and 5 take them as requirements for the platform, not as a claim of compliance.

## 2.2 Intended use, data and reference standard

IMDRF's SaMD definition statement is where a manufacturer states the intended medical purpose and the healthcare situation or condition the software is intended for.[1][2] We propose recording it early, together with the intended population, user, inputs, outputs and operating context, and linking later decisions to it. Data identity and legal authority are separate: possessing a file or having account access does not establish permission for transfer, commercial use or retraining.

Reference-standard documentation should explain how labels were obtained and what they mean. The Checklist for Artificial Intelligence in Medical Imaging (CLAIM) 2024 update asks authors to describe the method used to obtain the reference standard in enough detail for it to be replicated, and to give the rationale for choosing it together with its potential errors, biases and limitations.[14] A 2026 companion article adds explanation and examples for each checklist item.[26] Expert readings, laboratory confirmation and longitudinal outcomes can support different endpoints. Automated or assistive labeling is not categorically invalid, but its suitability and error structure must be established for the claim; a machine output must not silently become an expert or outcome-confirmed label. GMLP calls for fit-for-purpose reference standards whose limitations are understood.[3]

*For MAEA.* Intended use, the origin of data and the reference standard are facts the platform has to keep with the data. Section 5.2 describes what it records.

## 2.3 Development boundaries and evaluation

Training/test independence must address dependence associated with patients, sites and acquisition.[3] Multiple files do not necessarily represent independent clinical observations. In brain magnetic resonance imaging (MRI) classification, pooling slices from all subjects before a random split produced significantly inflated accuracy compared with splitting by subject.[32] The same failure arises whenever repeated measures of one individual are split across training and test sets.[33] A filename or acquisition group can help keep related material together without proving that different groups are distinct patients. The unit of analysis and the unit protected by a split therefore need explicit justification.

We propose retaining membership, grouping assumptions, preprocessing definitions and access history with each evaluation. A seed is not a historical split manifest, and a named holdout is not evidence that it remains untouched. Leakage is a documented methodological risk; a published cross-field survey illustrates mechanisms by which reported performance can become overoptimistic.[22] The survey does not establish prevalence for every development program.

For score-based classifiers, an operating threshold is part of the system definition. The data used to fit it, the criterion, any fallback and the population to which it is applied should remain visible. Metrics at a default threshold, metrics at a validation-selected operating point and evaluation-set diagnostic optima answer different questions. Keeping them distinct is our engineering policy, not a claim that one numeric threshold is universally appropriate. Calibration belongs in the same record: poorly calibrated predictions can be misleading and potentially harmful for clinical decision-making.[31]

*For MAEA.* The boundary between development data and test data has to be held by the system, which is why split locks and authorized evaluation are platform functions (Sections 5.3 and 5.4).

## 2.4 Handoff, monitoring and change

The extent of external validation should be proportionate to risk.[3] Releasing a model also requires specifying its dependencies, supported inputs, limitations and responsibilities. A package checksum can establish archive integrity without establishing that the restored model executes or that its evidence is adequate.

World Health Organization (WHO) guidance emphasizes continued assessment during actual use; GMLP and the guideline on fairness, universality, traceability, usability, robustness and explainability in AI (FUTURE-AI) likewise address lifecycle oversight.[11][3][12] Latency, uptime and request volume are operational signals, not substitutes for clinically relevant performance or distribution-shift assessment. Dataset shift, a mismatch between the data a model was developed on and the data it meets in use, calls for both vigilant clinicians and technical oversight, and algorithms should continue to be monitored and updated after they enter practice.[34][35] We propose retaining the validated baseline and modification history so that future questions can be assessed against the system actually studied. For planned modifications, the FDA guidance describes test data that are sequestered from training and tuning data, asks how the test set stays sequestered during retraining, and asks what safeguards apply when test data are used more than once.[4] We treat independent evaluation material as a methodological control in the same spirit.

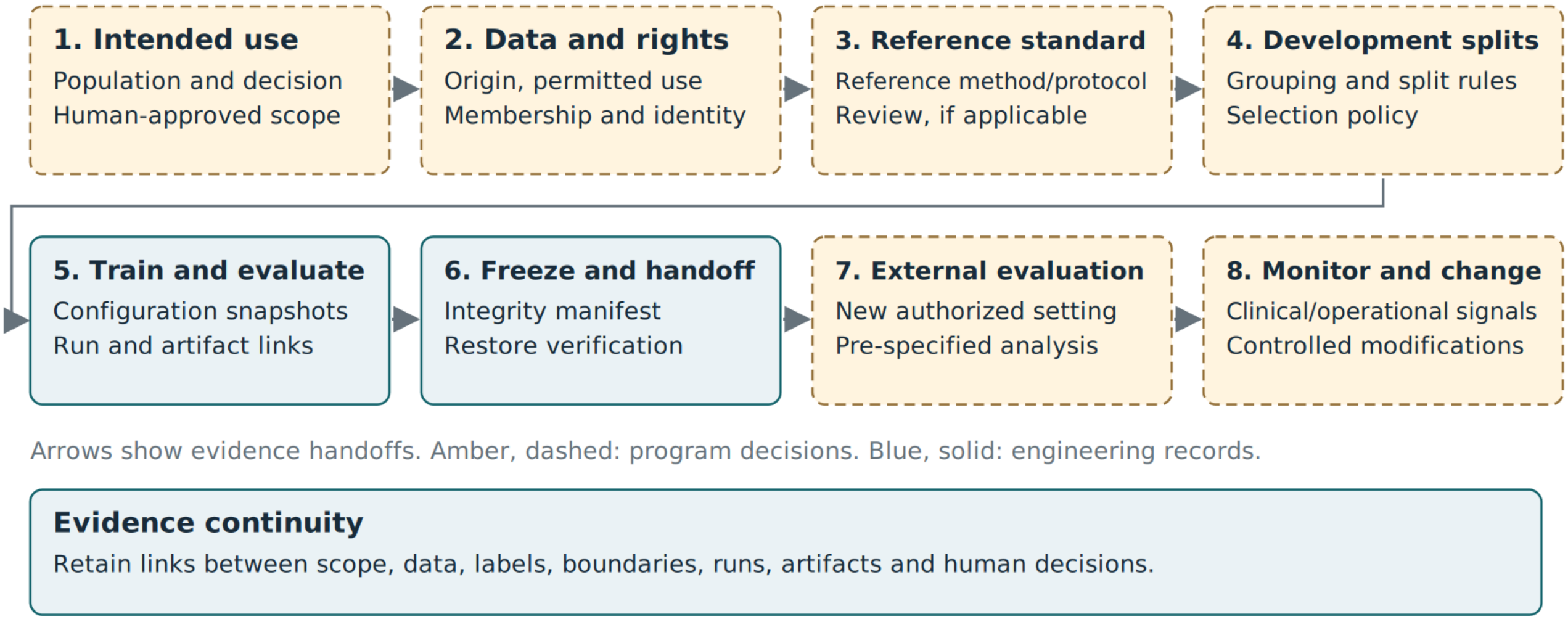

**Figure 1.** Schematic evidence requirements across the lifecycle, not a report that every stage has been implemented or demonstrated. Amber, dashed boxes are program decisions and blue, solid boxes are engineering records; both may require manual work. Arrows indicate evidence handoffs. The sequence is schematic and omits iteration. Authorization of an evaluation setting means permission for its use, which is separate from regulatory clearance; the diagram itself establishes neither permission nor approval.

*For MAEA.* A model should leave development with its threshold, configuration and version attached, and the same records are the baseline for monitoring and change (Sections 5.5 to 5.7).

## 2.5 Lifecycle standards, record-keeping norms and Japanese guidance

Medical-device software was governed by process standards before machine learning arrived. International Electrotechnical Commission (IEC) standard 62304 defines life cycle requirements for medical device software, and IEC 82304-1 applies to the safety and security of health software products that run on general computing platforms.[36][37] International Organization for Standardization (ISO) standard 13485 specifies quality management system requirements for organizations that provide medical devices, and ISO 14971 specifies a risk management process that explicitly includes software as a medical device.[38][39] In the United States the Quality Management System Regulation incorporates ISO 13485:2016 by reference and took effect on 2 February 2026.[40] We cite these standards for their scope; their full texts were not read for this paper. Evidence continuity is meant to sit inside such a quality system and to extend its records to data, labels, splits and model versions.

Record-keeping rules outside the device standards show what capture during work has long meant. United States rules for electronic records in closed systems require secure, computer-generated, time-stamped audit trails that record operator actions creating, modifying or deleting records.[41] United Kingdom data-integrity guidance for regulated good-practice activities, which does not itself extend to medical devices, expects data to be attributable, legible, contemporaneous, original and accurate.[42] Principle P11 applies the same expectation to development records.

Japan has its own instruments. Since 2020 a manufacturer can apply to have a change plan for a medical device confirmed in advance, a procedure we consider comparable in purpose to the FDA's predetermined change control plan.[43][4] A 2019 notification published evaluation indicators for AI-assisted medical imaging systems, including systems whose performance can be changed through post-market training.[45] A 2023 report to the Pharmaceuticals and Medical Devices Agency (PMDA) by its Science Board discusses AI-based SaMD, including the reuse of test data in post-market learning.[44] We note these sources and do not analyze Japanese requirements further.

*For MAEA.* These norms describe records that are attributable and made at the time of the work. Section 5.4 describes the run, tool and configuration records that MAEA makes as work proceeds.

# 3. Related work and positioning

## 3.1 Automated and agent-assisted model development

Automated machine learning (AutoML) lowered the expertise needed to build a model. Faes and colleagues evaluated automated deep learning software used by health-care professionals with no coding experience to develop medical image classifiers, and presented the work as a feasibility study.[46] Korot and colleagues compared six code-free platforms on four ophthalmic imaging datasets. Mean F1 scores ranged from 72.0 to 93.9 across platforms, with no significant difference among the three leading ones.[47] A later tutorial sets out each stage of an AutoML imaging project and notes that models for direct clinical care must meet the same regulatory standards as conventional ones.[48] For clinical prognosis, AutoPrognosis automated the design of predictive modeling pipelines, and its successor added explanation tooling and demonstrator deployment.[49][23] A review of the field identified both opportunities and barriers for AutoML in healthcare.[50]

A second strand replaces the configured pipeline with a language-model agent that writes and runs code. Arasteh and colleagues compared models produced by a language model's analysis tool on clinical-trial datasets with expert re-implementations.[24] A reported lack of statistically significant differences in such work is not equivalence or clinical validation. Benchmarks give a sober picture of autonomy. The machine-learning engineering benchmark (MLE-bench) evaluates agents on machine-learning engineering competitions and documents limitations in debugging and recovery.[25] On the machine-learning agent benchmark (MLAgentBench), success rates span from 100% on well-established datasets to 0% on recent challenges.[52] AI-Driven Exploration in the Space of Code (AIDE) frames machine-learning engineering as a code-optimization problem solved by tree search over candidate solutions.[51] None of these settings is clinical deployment. In MAEA, agent assistance is scoped to planning, configuration and technical execution, and what the agent does is recorded (Section 5.4).

## 3.2 Why evidence gets lost

Agents and AutoML increase the number of intermediate states a project generates. The concern that such states go unmanaged predates them: Sculley and colleagues listed data dependencies and configuration issues among the hidden technical debt of machine-learning systems.[53] Empirical reviews show the consequence. A review of machine-learning models for coronavirus disease 2019 (COVID-19) imaging found none of the identified models to be of potential clinical use, because of methodological flaws or underlying biases.[54] A review of machine learning for medical imaging describes leakage that arises when repeated measures of one individual are split across training and test sets.[33] An interview study of practitioners working on high-stakes AI found compounding "data cascades" to be pervasive, invisible and delayed.[55] The leakage survey cited in Section 1.1 found the problem in seventeen fields.[22] These failures originate upstream of the model and surface late. That is the case for keeping evidence attached while the work is done.

### 3.3 Existing evidence and provenance infrastructure

Much of the needed machinery exists. MLflow records experiment code, parameters, input data, metrics and artifacts.[18] Data Version Control (DVC) supports data and model versioning and reproducible pipeline definitions.[19] The provenance ontology (PROV-O) supplies a vocabulary for representing and exchanging provenance.[20] Datasheets document a dataset's motivation, composition, collection and recommended use; data cards give structured summaries of the facts stakeholders need across a dataset's lifecycle; model cards accompany trained models with their intended use and evaluation.[21][57][56] Research Object Crate (RO-Crate) packages the items behind a research outcome together with their identifiers, provenance and relations.[58] These are antecedents of evidence continuity. Interoperating with them is a development direction for MAEA; no PROV-O or RO-Crate integration is implemented.

The distinction that matters here is between retaining a record and enforcing a study or permission policy. Tracking tools retain what they are given. A development environment for regulated work also has to decide what may happen next: whether a split may change, whether a run may read a holdout, whether a bundle may leave. Section 5 reports which of those decisions MAEA enforces and which it leaves to people.

### 3.4 Responsible development and reporting

WHO guidance and FUTURE-AI motivate accountability, traceability and continued evaluation.[11][12] Transparent Reporting of a Multivariable Prediction Model for Individual Prognosis or Diagnosis with Artificial Intelligence (TRIPOD+AI) and CLAIM recommend transparent reporting of prediction-model and imaging-AI studies.[13][14] Developmental and Exploratory Clinical Investigations of Decision Support Systems Driven by Artificial Intelligence (DECIDE-AI) addresses early live clinical evaluation, while Standard Protocol Items: Recommendations for Interventional Trials–Artificial Intelligence (SPIRIT-AI) and Consolidated Standards of Reporting Trials–Artificial Intelligence (CONSORT-AI) address trial protocols and trial reports.[15][16][17] Reporting recommendations say what readers need in order to assess a study. They presuppose that the facts were kept.

MAEA is an engineering environment in which those facts are recorded during ordinary work.

### 3.5 Systems similar to MAEA, and how MAEA differs

Besides the code-free platforms and coding agents of Section 3.1, four kinds of system share part of MAEA's aim. Each is described here in its authors' own terms.

- **Self-configuring methods.** The "no new net" segmentation method (nnU-Net) configures itself for a new task, including preprocessing, network architecture, training and post-processing.[63] MAEA's built-in agent starts from the same two inputs, a dataset and an objective.
- **Frameworks.** The Medical Open Network for AI (MONAI) is a community-supported framework that extends PyTorch for medical data and provides model architectures, transformations and utilities for developing and deploying medical AI models.[64] A framework is something a developer builds with. MAEA is a running platform that holds the data, runs the work and keeps the records.
- **Research imaging platforms.** The Joint Imaging Platform provides federated analysis for a research consortium: image data remain in the institutions where they originated, while analysis algorithms are shared. Its authors announced that its core would be released as an open-source project named Kaapana.[65] Its concern is where data and algorithms may travel between sites. MAEA's concern is what remains known about a model and its data inside one development program.

- **Agent frameworks for machine learning.** AutoML-Agent is a multi-agent framework for the full pipeline, from data retrieval to model deployment, which takes a user's task description and delivers deployment-ready models.[66] The agents of Section 3.1 work in a similar way, by writing and running code.[25][51] MAEA takes a different route. Its own agent, or an external one, works through a fixed set of platform tools, and the platform's controls apply whoever calls them.

What sets MAEA apart is what it treats as the product. The systems above aim at a well-configured model, or at the means to build, share or run one. MAEA aims at a model together with the record of how it was produced: which data and split, which configuration and weights, which threshold, and who authorized each protected step. Three features follow from that aim: splits that are locked and checked by digest, evaluation on protected data that needs a stored authorization, and an interface through which an external agent can do the work under those controls.[62] We ran no comparison with these systems and make no claim that MAEA produces better models.

# 4. Design principles, and what MAEA provides for each

Section 2 described what the SaMD lifecycle requires a development environment to keep known. This section turns those requirements into eleven design principles, P1 to P11. Each principle states a Requirement, the reason the lifecycle demands it (Why), the Failure mode seen when it is absent, and what MAEA provides for it at the audited revisions (In MAEA). Section 5 describes the implementation. Table 1 records the guidance each principle rests on.

## 4.1 Derivation

We derived the principles by reading the guidance in Section 2 for statements about what must remain known about data, labels, splits, models and decisions, and grouping those statements by the record that would preserve them. Table 1 shows the basis of each principle so that readers can see which parts of the framework rest on published guidance and which on our own judgment. A principle is Direct when the cited guidance states the requirement, Adapted when we apply a broader requirement to development tooling, and Proposed when we found no counterpart in the guidance reviewed. Seven principles are Direct, three are Adapted and one, P9, is Proposed. The distinction between Direct and Adapted turns on whether the guidance states the record itself: P5 is Direct because representativeness is the stated requirement, while P1 is Adapted because the guidance asks for representative data but does not ask for a per-sample record of origin and rights. Each principle title in Section 4.2 carries its kind.

**Table 1.** Guidance basis of each principle. Kinds are defined in the text.

| Principle | Guidance basis | Kind |
| --- | --- | --- |
| P1 Preserve origin and permission separately | Datasets representative of the intended population (IMDRF principle 3) [3]; data collection processes and origin of data (AI Act Article 10(2)(b))* [8]; consent and collection questions for dataset documentation [21] | Adapted |
| P2 Record how reference labels were produced | Fit-for-purpose reference standards with understood limitations (IMDRF principle 5) [3]; method and rationale for the reference standard (CLAIM items 14 and 15) [14] | Direct |
| P3 Preserve addressable dataset states | Dataset documentation questions on versions and maintenance [21]; data versioning practice [19] | Adapted |

| Principle | Guidance basis | Kind |
| --- | --- | --- |
| P4 Protect justified development boundaries | Training datasets independent of test sets, considering patients, sites and acquisition (IMDRF principle 4) [3]; leakage survey [22] | Direct |
| P5 Make coverage assessable against the claim | Representative datasets (IMDRF principle 3) [3]; the fairness principle of FUTURE-AI [12] | Direct |
| P6 Link outputs to their producing state | The traceability principle of FUTURE-AI [12]; stating which algorithm version was used (SPIRIT-AI 11a, CONSORT-AI 5) [16][17]; experiment tracking and provenance vocabularies [18][20] | Direct |
| P7 Verify handoff at the claimed scope | Clear, essential information for users, including acceptable inputs and known limitations (IMDRF principle 9) [3]; algorithm version in trial protocols and reports [16][17] | Adapted |
| P8 Monitor behavior against the relevant baseline | Deployed models monitored and retraining risks managed (IMDRF principle 10) [3]; continuous assessment during actual use [11] | Direct |
| P9 Distinguish measured, declared and unknown properties | None found | Proposed |
| P10 Retain human decisions and responsibility | Humans remain in control of medical decisions [11]; multi-disciplinary expertise across the life cycle and assessment of the human-AI team (IMDRF principles 1 and 7) [3] | Direct |
| P11 Capture records during work, with explicit retention | The traceability principle of FUTURE-AI [12]; automatic recording of events over the system lifetime (AI Act Article 12)* [8] | Direct |

* Where the AI Act's high-risk requirements apply.

## 4.2 The principles

### P1. Preserve origin and permission separately. (Adapted)

- *Requirement.* Link each sample to its source and to the rights held for use, transfer, retention and future work. Treat absent authority as absent; do not infer it from account access or availability.
- *Why.* Intended use is defined over a population, and a claim that data represent that population cannot be checked without knowing where each sample came from.[3] Permission is a separate constraint, because retraining can occur long after collection and outside its original basis.
- *Failure mode.* Data that are technically sound but cannot be shown to be usable for the purpose at hand.
- *In MAEA.* Each sample keeps a reference to its source file or a digest of its upload, and access to it is governed by dataset roles and scoped credentials (Section 5.2). The record of rights itself is future work (Section 7.2).

### P2. Record how reference labels were produced. (Direct)

- *Requirement.* Preserve the label's author or source, the protocol version, the reading design and the adjudication method where applicable. Distinguish machine-origin labels from expert readings, and both from outcome confirmation.
- *Why.* The reference standard sets the ceiling on what a performance claim can mean. Guidance asks for reference standards that are fit for purpose, with their limitations understood, and for a description detailed enough to replicate.[3][14] That is possible only if the protocol was recorded when the labels were made. A fit-for-purpose standard need not be human-generated.
- *Failure mode.* Annotation rounds that cannot be compared because the guideline changed without a record.
- *In MAEA.* Annotations are stored per sample, can be imported and exported, and are marked when the inference runner made them. Reviewer corrections record who made them (Section 5.2). A recorded labeling protocol is future work (Section 7.2).

### P3. Preserve addressable dataset states. (Adapted)

- *Requirement.* Record membership and derivative relationships, and distinguish a mutable dataset object from a sealed version.
- *Why.* Every later artifact refers to a dataset. If the referent can change while the reference stays the same, the evidence chain becomes ambiguous. A name, seed or hash cannot by itself guarantee that historical content remains recoverable.
- *Failure mode.* Silent mutation in place: a dataset is corrected or extended while earlier results continue to cite it by name.
- *In MAEA.* Preparation lineage and split membership are stored, and in the demonstration each pipeline's stored configuration carried its own membership lists (Sections 5.3 and 6). Sealed versions are future work (Section 7.2).

### P4. Protect justified development boundaries. (Direct)

- *Requirement.* Declare the grouping and analysis units, preserve assignments and control reuse according to the study design.
- *Why.* Guidance requires training and test data to be appropriately independent, with dependence related to patients, sites and acquisition considered.[3] Leakage inflates reported performance, and the errors behind it may not be apparent from reading the finished paper.[22]
- *Failure mode.* Correlated material from one subject on both sides of an evaluation boundary, or a test set consulted so often during tuning that it no longer estimates anything. A lock on assigned samples is narrower than validated patient grouping.
- *In MAEA.* Prepared splits are validated before locking, a lock cannot be reversed, carving preserves the test membership (Procedure 1) and evaluation on protected data needs a stored authorization (Procedure 2).

### P5. Make coverage assessable against the claim. (Direct)

- *Requirement.* Retain the relevant site, acquisition and population metadata where lawful and available.
- *Why.* Evaluation data should represent the intended population, and performance should hold across individuals and groups.[3][12] Missing attributes limit what can be assessed, and a display filter cannot recover them.
- *Failure mode.* Class balance mistaken for subgroup validation.
- *In MAEA.* Quality summaries and composition queries describe what a dataset contains (Section 5.3). Subgroup reports are future work (Section 7.2).

### P6. Link outputs to their producing state. (Direct)

- *Requirement.* Associate artifacts and reported metrics with dataset references, the executed configuration, the implementation and policy version, and the run identity. Keep nullable fields, backfilled baselines and unobserved runtime state explicit.
- *Why.* Traceability guidance asks for mechanisms that document the complete trajectory of an AI tool from development to use, and trial reporting asks which version of an algorithm was used.[12][16][17]
- *Failure mode.* A reported number that cannot be resolved to the data and configuration that produced it.
- *In MAEA.* Runs, model versions, configurations and checkpoints are linked records, and the decision threshold is stored with the model together with how it was chosen (Sections 5.4 and 5.5).

### P7. Verify handoff at the claimed scope. (Adapted)

- *Requirement.* Check package integrity, compatibility and, where promised, loading and execution of the restored candidate. Record the archive scope and the supported model families.
- *Why.* Users are to be given acceptable inputs, known limitations and the characteristics of the data used.[3] A handoff that drops these, or a package that restores to something other than the evaluated model, breaks the link between the evidence and the thing deployed.
- *Failure mode.* A valid digest on an archive whose model does not load, or loads with substituted weights.
- *In MAEA.* A trained model leaves as a checked bundle, and a strict restore verifies the archive digest and runs the restored model once before accepting it (Section 5.6).

### P8. Monitor behavior against the relevant baseline. (Direct)

- *Requirement.* Separate operational health from input-distribution, case-mix and clinical-performance monitoring. Define who investigates a warning and what evidence supports a modification.
- *Why.* Guidance calls for ongoing monitoring of deployed models with managed retraining risk, and for continuous assessment during actual use.[3][11]
- *Failure mode.* Uptime and latency read as evidence of maintained clinical performance.
- *In MAEA.* Deployments record which model version served each execution, health checks and alerts exist, and executions and reviewer corrections can be brought back into a dataset (Section 5.7). Drift control is future work (Section 7.2).

### P9. Distinguish measured, declared and unknown properties. (Proposed)

- *Requirement.* Measure properties when feasible and retain the method and scope. Record a property that cannot be measured as unknown.
- *Why.* Preprocessing and evaluation behave according to what the data are, whatever a configuration asserts about them. This principle is our own proposal.
- *Failure mode.* A sampled estimate reported as an exhaustive inventory, or a configured hint inherited as fact.
- *In MAEA.* Unavailable image dimensions are recorded as unknown, a configuration baseline records whether it was captured or reconstructed, and metrics at the default threshold, at the validation-selected threshold and at diagnostic optima are kept apart (Sections 5.4, 5.5 and 5.8).

### P10. Retain human decisions and responsibility. (Direct)

- *Requirement.* Identify the authority for study design, clinical interpretation and release. Record acceptance, revision and unresolved limitations.
- *Why.* WHO guidance holds that humans should remain in control of health-care systems and medical decisions, with responsibility and accountability made explicit.[11] Device guidance asks for multi-disciplinary expertise across the life cycle.[3]
- *Failure mode.* Technical approval of a configuration read as clinical sign-off.
- *In MAEA.* Plans are confirmed by their fingerprint, configuration versions record who produced them, evaluation requests are stored as authorizations and reviewer corrections are attributed (Sections 5.2 and 5.4).

### P11. Capture records during work, with explicit retention. (Direct)

- *Requirement.* Generate evidence links as part of normal workflows and state what is retained, mutable or pruned.
- *Why.* A record made at the time of the work can be checked; a record reconstructed later can only be believed. The traceability principle asks for continuous documentation over a tool's lifetime.[12]
- *Failure mode.* A plausible narrative written afterwards and presented as contemporaneous capture.
- *In MAEA.* Run events, tool executions and configuration versions are written as the work happens, and exports carry integrity checks (Sections 5.4 and 5.6). Event retention is limited (Section 7.2).

# 5. MAEA: architecture and capability audit

## 5.1 System overview and how capabilities were verified

MAEA is a development platform built by ModAstera. It has three parts: a web interface, a backend that holds datasets, tasks, configuration records and model versions, and a machine learning (ML) service that trains, evaluates and serves models (Figure 2). The backend dispatches work to the ML service, and the ML service reads run data back from the backend with a credential scoped to the run (Section 5.2). An agent interface lets an external AI agent call the backend under the same account controls as a person.

The October 2026 audit covers 57 capabilities at three dated revisions of the platform, identified in Appendix A. Its inventory and evidence labels are preserved as a historical baseline, not represented as a December inventory or expanded by the BBBC038 observations in Sections 6.7 to 6.9. For each capability we read the defining fields, functions, constraints and call paths. Documentation and module names were not taken as proof. The source is proprietary, so this paper refers to components by name and describes two of its controls as procedures.

Each capability is described on two axes (Table 2). Maturity says how far the behavior goes. Evidence says whether the behavior has been shown in recorded work or is described from source.

**Table 2.** Labels used in the capability audit.

| Axis | Label | Meaning |
| --- | --- | --- |
| Maturity | Implemented | The stated behavior exists at the audited revision |
| Maturity | Partial | A related behavior exists but is narrower or conditional relative to the principle |
| Maturity | Not yet built | The behavior was not found. The label is not a delivery commitment |
| Evidence | Demonstrated | The behavior left a record in the historical classification work of Sections 6.1 to 6.6 used for the October audit |
| Evidence | Described from source | The defining code was read at the October audited revision; demonstration was not established in that baseline |

**Historically demonstrated in real work.** Seventeen capabilities were recorded as used in the classification work of Sections 6.1 to 6.6 for the October audit. Twelve were used in the project itself, in which an AI agent took a public dataset from registration to a single authorized test evaluation: the registration of local files, the locking of prepared splits and the locked boundary, the agent interface, stored seeds, ordered run events, model-version records, the captured configuration baseline, threshold provenance and candidates, probability calibration and evaluation authorization. Five more were used when the model was handed off on Day 55 of Section 6: access through an application programming interface (API) key, archive integrity, the trained-model bundle, the strict restore and deployment attribution. The other 31 implemented or partial capabilities were described from source in that baseline. The later segmentation exercise adds task-specific evidence but does not promote an entire capability to demonstrated or alter these totals without a new version-bound ledger.

Table 3 summarizes the audit, and Appendix B lists all 57 capabilities.

**Table 3.** October 2026 capability-audit baseline by maturity and historical evidence. Counts are not a December reassessment.

| Maturity | Capabilities | Demonstrated | Described from source |
| --- | ---: | ---: | ---: |
| Implemented | 23 | 6 | 17 |
| Partial | 25 | 11 | 14 |
| Not yet built | 9 | 0 | Not applicable |
| Total | 57 | 17 | 31 |

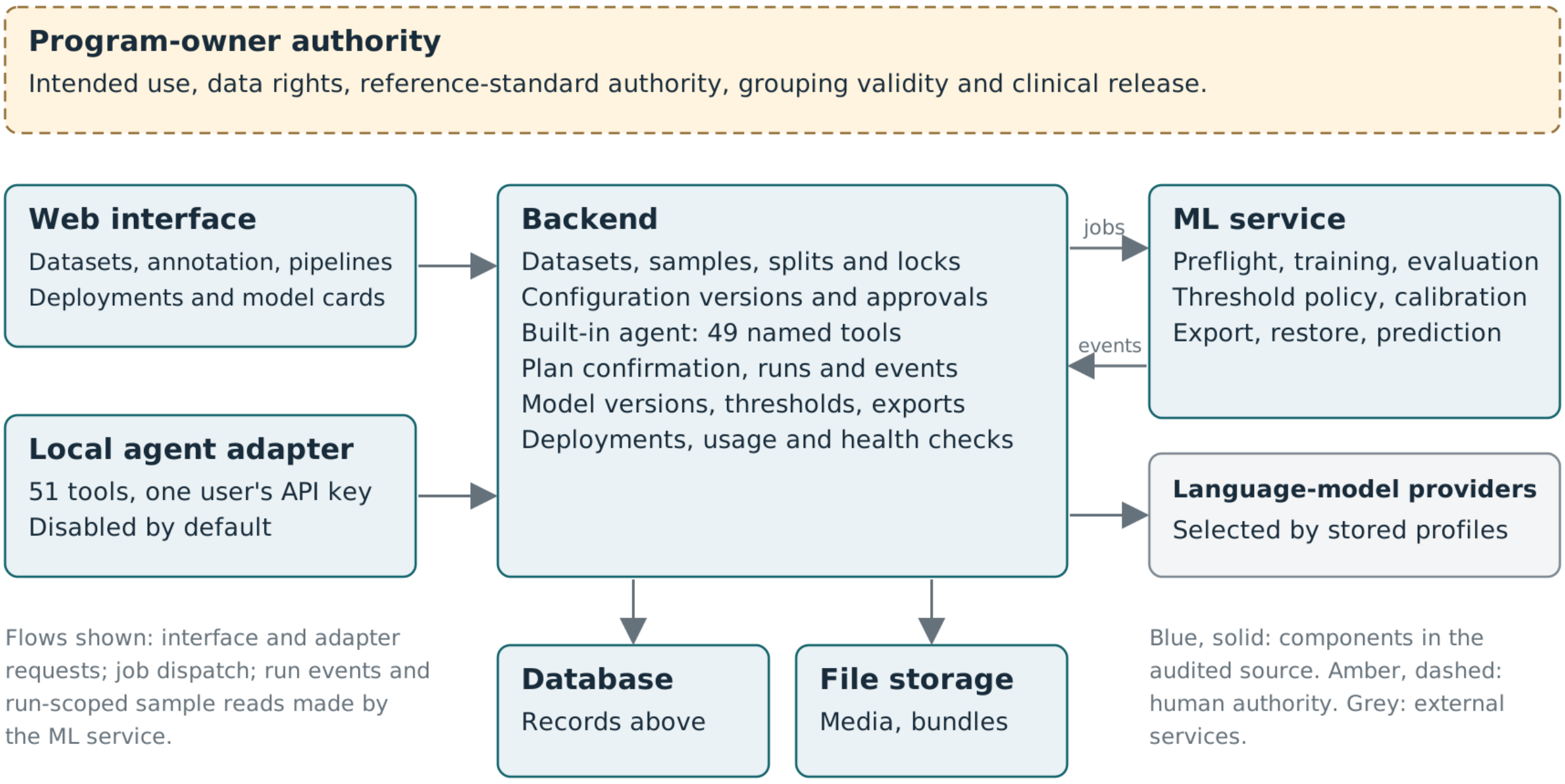

**Figure 2.** MAEA components and the flows between them at the audited revisions. The web interface and the agent adapter call the backend. The backend dispatches jobs to the ML service, which returns run events and reads samples with a run-scoped credential. Language-model providers are external. The diagram shows components found in the October source audit, not an executed end-to-end workflow or automatic human approval. Tool counts are historical interface counts, not demonstrations of every tool. Appendix B gives the baseline maturity of each capability.

## 5.2 Intake, access and annotation

**Data stay where they are, or travel with a digest.** Samples can be registered by reference to a local file without copying it, which is how the 5,371 images of Section 6 were registered. Uploaded files receive a 256-bit Secure Hash Algorithm (SHA-256) digest when they are saved.

**Access is scoped.** Dataset visibility settings, per-dataset roles and hashed, revocable API keys control access. Each training or evaluation run pins a service credential for the ML service. The credential is limited to read-only access to that run's datasets and stops working once the run has ended.

**Annotations can be queried and exchanged.** Label and value projections support annotation queries, and import and export paths support specific exchange formats. A dedicated mutation path normalizes annotation structure. Annotations created by the platform's inference runner are marked as machine-made.

**Reviewer corrections are attributed.** Clinician-review endpoints record corrections to the outputs of deployed models, with the reviewer profile, the corrected label, optional confidence, a reason code and a note. A second endpoint adds the corrected label to a feedback dataset bound to the deployment, with the reviewer's identity and the time.

### 5.3 Dataset lineage and protected splits

**Lineage.** Dataset preparation records the source dataset and the recipe. Split membership is stored, seeded class-stratified assignment is available, and allocation helpers preserve existing assignments and report conflicts. In the project of Section 6 the stored configuration of each pipeline also carried its own lists of training, validation and test members, so the membership a run was configured with could be read back from the pipeline itself.

**Locked splits.** Externally prepared split assignments are accepted for locking only when they are disjoint, cover every sample in the dataset and contain no foreign members. A lock cannot be reversed through the dataset interface. Locked training data can still be divided into training and validation by a dedicated carving operation, which checks that the test membership did not change (Procedure 1).

**Procedure 1.** Carving a validation set from a locked training split without changing the test split.

1. Lock the dataset record. Require that its splits are locked and that its validation set is empty.
2. Require that the requested sample identifiers are unique and that every one belongs to the current training split.
3. If the caller states the expected sizes of the training, validation and test splits, require that each matches the current membership.
4. Compute a digest of the test membership: the SHA-256 of the test sample identifiers, sorted and joined by line breaks.
5. In one transaction, move the requested samples from training to validation, record the split strategy and the seed, and compute the digest again.
6. If the two digests differ, abort the transaction. Otherwise return both digests and the split sizes before and after.

*Guarantee.* The test membership after the operation equals the test membership before it, or nothing changes.

**Grouping and data quality.** For data that come without patient identifiers, a utility in the agent interface groups files that share a filename stem and assigns whole groups to splits under a recorded seed. Quality summaries cover missingness, constant fields, class imbalance and exact-hash duplicates, and metadata and label filters support composition queries.

### 5.4 Agents, configuration and run records

**Two ways to drive MAEA.** Inside the platform, MAEA's own agent turns a dataset and an objective into a training pipeline. It works through a fixed registry of 49 named tools that cover dataset analysis, component selection, planning, configuration validation, run control, monitoring and result summary. Outside the platform, an adapter offers 51 tools to an external AI agent through the Model Context Protocol.[62] The adapter runs as a local process, acts with one user's API key and has to be switched on deliberately. It leaves out account management, key management and direct calls to the ML service. Programs can reach the backend through its Hypertext Transfer Protocol (HTTP) interface with an API key.

**The built-in agent has source-described execution records.** Each tool execution is stored with its tool name, input, output, status and timestamps. Each configuration version records whether the system, the user, the agent or a repair step produced it, its difference from the previous version and a user-approval flag. The language model used for each purpose is selected through stored profiles, and a generated model card records whether a language model wrote it and which one.

**Plans are confirmed before they run.** The ML service checks a configuration before execution. The backend resolves the plan for a run, covering architecture, training, data, evaluation, policy versions and ML profile, computes a fingerprint of it and requires the caller to confirm that fingerprint. A stale or missing confirmation is rejected, and the confirmed fingerprint is stored with the run.

**Runs and model versions are records in their own right.** Model versions are numbered, run events are ordered, and a pipeline cannot have two unfinished runs. Seeds and reproducibility policies are stored with the configuration. A baseline of the training configuration is captured, with a note of whether it was captured at the first run or reconstructed later.

**Evaluation on protected data needs a stored authorization.** A training run can be set to defer evaluation and to be denied the test split, as the runs of Section 6 were. Opening the test split is then a separate, explicit request. The platform stores an authorization with the evaluation run and checks it again at the moment of execution (Procedure 2).

**Procedure 2.** Authorizing an evaluation-only run and re-checking the authorization before it starts.

1. When an evaluation is requested, require an identifiable requester, a model version that belongs to the pipeline, and a requested dataset that matches the dataset stored with the pipeline.
2. Store with the new run an authorization that names the requester, the pipeline, the model version, the dataset and the time.
3. Before the evaluation starts, lock the run, the pipeline and the dataset. Check that the run is the pipeline's current run, is an evaluation-only run and has not ended.
4. Check that the stored authorization names the same requester, pipeline and model version as the run, and exactly the dataset about to be evaluated.
5. If any check fails, the evaluation does not start.

*Guarantee.* An evaluation-only run starts only on the pipeline, model version and dataset that an identified requester authorized.

### 5.5 Thresholds and calibration

**The decision threshold is chosen on validation data and travels with the model.** Supported binary-classification policies record objective, feasibility, fallback and version, with selection on validation outputs. Default-threshold metrics, validation-selected operating metrics and diagnostic optima on the evaluation set are kept distinct. A versioned policy considers every unique-score candidate, and only the points returned for display are capped. At inference, predictors resolve the threshold metadata from the checkpoint, allow explicit runtime overrides and return the resolved metadata with the prediction.

**Stability and calibration.** Threshold stability is analyzed by a bootstrap over validation samples, and probability calibration can use sample-stratified cross-fitting. Detection models have confidence-sweep diagnostics.

### 5.6 Export, restoration and documentation

**A trained model can leave the platform as a checked bundle.** Export and import run asynchronously with integrity checks. A dedicated trained-model bundle removes dataset references from the exported pipeline record and checks that its manifest and its checkpoints agree.

**Restoration has scoped verification.** A strict restore path requires the expected digest of the archive and the identifier of the source pipeline. It then loads the model, passes an input through it and checks the output. Section 6.5 reports its historical live-platform use on a real model, including the later behavioral discrepancy. Section 6.9 separately reports an isolated native-library exercise, not a live restore route. Migration receipts make a repeated restore of the same bundle safe.

**Model cards.** The platform generates technical model cards, short documents that accompany a trained model,[56] and keeps the evidence context from which each card was generated.

### 5.7 Deployment, review and monitoring

**Deployment.** A deployment selects a model version and a checkpoint stage, and usage records retain the selection that was resolved for each execution. Explanation interfaces serve supported model families and report an unsupported state for the others.

**Monitoring.** Operational telemetry, health targets and health checks exist, with an alert cooldown, named recipients and an alert-event log. Recorded deployment executions can be imported into a dataset, annotated with the deployed model's own outputs and marked as machine-made. Reviewer corrections enter through the endpoints of Section 5.2. Together these give later review and retraining a starting point.

### 5.8 Measured properties and interfaces

Image-header geometry analysis uses bounded sampling and records unavailable dimensions as unknown, in line with P9. The web interface has export, status and model-card surfaces. The dedicated bundle and the strict restore are offered through the HTTP interface.

### 5.9 From lifecycle stage to capability

Table 4 relates the lifecycle stages of Figure 1 to the principles, to the capability sections and to the demonstrations. What is partial or not yet built in each area is collected in Section 7.2.

**Table 4.** Crosswalk from lifecycle stage to principle, capability section and the demonstration evidence of Section 6. P10 and P11 apply at every stage.

| Lifecycle stage (Figure 1) | Principles | Capabilities | Section 6 evidence |
| --- | --- | --- | --- |
| 1. Intended use | P10 | 5.6 | Table 7, row 18 (claim boundary: research use only); the intended-use record is not yet built (Table 15) |
| 2. Data and rights | P1, P3 | 5.2, 5.3 | Table 7, rows 1, 4, 5; Section 6.7 |
| 3. Reference standard | P2 | 5.2 | Table 7, row 2; Section 6.7 |
| 4. Development splits | P4, P5 | 5.3 | Table 7, rows 3, 6, 7; Sections 6.7 and 6.8 |
| 5. Train and evaluate | P6, P9 | 5.4, 5.5, 5.8 | Table 7, rows 8 to 17, 19; Sections 6.7 and 6.8 |
| 6. Freeze and handoff | P7 | 5.6, 5.7 | Section 6.5 (live platform); Section 6.9 (isolated) |
| 7. External evaluation | P4, P10 | 5.4 | Not yet demonstrated |
| 8. Monitor and change | P8 | 5.7 | Not yet demonstrated |

# 6. Demonstrations: research use, later reconstruction and scoped handoff

This section follows the same sequence in two settings: actual research use of MAEA, later reconstruction of the retained evidence and a separately bounded handoff assessment. Sections 6.1 to 6.6 retain the historical classification example, including its unresolved behavioral mismatch; Sections 6.7 to 6.10 add the later development-only segmentation example without replacing that outcome. The historical work is Project Beacon, an internal ModAstera research project that trains and evaluates chest-radiograph classifiers on public datasets. It is for research use only, and none of its models is clinically validated. We follow one of its tracks, on the public pediatric chest-radiograph dataset released by Kermany and colleagues.[59][60] A second track, on a public tuberculosis dataset whose official test labels are not released, is not used here.

## 6.1 How the work was carried out

MAEA was used as a tool by an external AI agent (Section 1.2). The agent worked through MAEA's agent interface. It registered the data, set and locked the splits, created and launched the training pipelines, read back their results and requested the evaluations. The project owner directed the agent, gave the approvals the project required and occasionally intervened by hand, through MAEA's web interface or through instructions to the agent. MAEA's built-in agent was not used for this result.

Some steps were done outside MAEA with project scripts: downloading the archive, removing duplicate images, inferring patient groups from file names and comparing the candidate models on validation data. The project ran in August and September 2026, on earlier revisions of the platform than those audited in Section 5. Days in this section are counted from Day 0, 19 August 2026, when the public archive was downloaded.

## 6.2 Using MAEA, step by step

Table 5 gives the steps in order, how each was done and the record it left.

**Table 5.** Steps of the demonstration. Day 0 is 19 August 2026 (Day 14: 2 September; Day 55: 13 October).

| Day | Step | Done through | Record left |
| --- | --- | --- | --- |
| 0 | The public archive was downloaded, exact duplicates were removed and patient groups were inferred from file names | Project scripts | Dataset note with license and archive digest; per-image manifest |

| Day | Step | Done through | Record left |
| --- | --- | --- | --- |
| 1 to 2 | On a first registration of the data, a test split was evaluated without the approval the project required. The gap was traced to one execution path of the platform and closed | Platform change | Incident record. Evaluation-only runs have carried a stored authorization since then (Procedure 2) |
| 3 | The images were registered by reference, 5,371 samples with one label each. The archive's own test folder became the test split of 618 images, and the splits were locked | Agent interface | Dataset registration with split lock, strategy and seed |
| 3 | A validation set of 475 images was carved from the locked training data | Agent interface, Procedure 1 | Test-membership digest, equal before and after |
| 7 | A pipeline was created for the traced model and trained in 32 minutes, with evaluation deferred and the test split denied | Agent interface | Pipeline configuration with its own membership lists; run record; model version; checkpoint; validation-selected threshold |
| 9 | The traced model's configuration was copied into a project package dated 28 August, and a validation replay was run on the frozen checkpoint. The replay gave a different threshold (0.4304 against the stored 0.3206), so the model was excluded from ranking until the seven candidates were rerun twice under one corrected procedure on Day 13 | Project scripts | Model package; recorded replay mismatch |
| By 10 | Seven candidate models had been trained | Agent interface | One pipeline, run and model version per candidate |
| 13 | The seven candidates were rerun twice under one validation procedure, with identical outputs, and ranked by the area under the curve (AUC) for the receiver operating characteristic (ROC) on validation data | Project scripts on the stored checkpoints | Ranking, with the traced model first |
| 14 | On this dataset, the top three validation-ranked candidates, plus the fourth-ranked candidate under a same-day authorized extension, were each evaluated once on the locked test split. The traced model's evaluation took 32 seconds | Agent interface, Procedure 2 | Evaluation run with stored authorization; stored result |
| 14 to 15 | A reconstruction of the evaluation found that two configured image transforms had not been applied at evaluation. A contract for the splits a transform applies to was added to the ML service the next day | Project scripts; platform change | Finding recorded. The evaluation was not rerun |
| 55 | The result was traced back through its records | Read-only database session; project files | Section 6.4 |
| 55 | The model was exported, restored with verification, deployed and asked for predictions on the validation images | HTTP interface; agent interface | Section 6.5 |

### 6.3 The result

The dataset record holds retinal and chest-radiograph images and is distributed under a Creative Commons Attribution license.[60] The chest radiographs are of children and are labeled normal or pneumonia.[59][61] The original study presented its chest-radiograph experiment as a demonstration that a system built for retinal images applied more generally.[59] A later review reports that the study trained on 5,232 images and tested on 624, with the figures in the first column of Table 6.[61]

The traced model is a ConvNeXt V2 Tiny classifier. It was fine-tuned through the platform and evaluated once on the 618 test images, 387 labeled pneumonia and 231 labeled normal. At the threshold chosen on validation data it classified 572 of the 618 correctly.

**Table 6.** Published figures and the traced result. The two columns come from different protocols and are shown side by side for context. Intervals are 95% percentile intervals from an image-level bootstrap that the project computed after the evaluation.

| Measure | Originally published [59], as reported in [61] | Project Beacon, traced result |
| --- | --- | --- |
| Test images | 624 | 618 |
| Accuracy | 92.8% | 92.6% (90.5 to 94.5) |
| Sensitivity | 93.2% | 93.8% (91.2 to 96.1) |
| Specificity | 90.1% | 90.5% (86.6 to 93.9) |
| Area under the ROC curve | 96.8% | 97.6% (96.5 to 98.6) |

The traced result falls in the range of the published one. That is the strongest wording the records support, for three reasons.

- **The data differ.** The project removed exact duplicate images, which left 618 of the 624 test images. It also excluded from development 453 images whose inferred patient appears in the test folder as well.
- **The method differs.** The architecture, the training recipe and the rule for choosing the threshold are the project's own.
- **The project's own rule says so.** An acceptance rule written on Day 0, before any model was trained on this registration of the data, treats published figures as context unless the protocol is matched.

The traced figure is also the highest test ROC AUC of four (97.6%, against 96.2%, 95.1% and 94.9%). On this dataset, the Day 14 evaluation plan authorized one test-split evaluation each for the top three validation-ranked candidates. A same-day authorized extension added the fourth-ranked candidate under the same one-evaluation and fixed-threshold rules, without altering the Day 13 ranking. The traced model had been ranked first on validation data before the split was opened. At their validation-chosen thresholds, two of the other three reached a sensitivity of 99.5% with a specificity of only 46.8% and 59.3%, and the fourth reached 92.0% and 90.0%. No interval or significance test for differences between the four was specified in advance.

### 6.4 Tracing the result 41 days later

On Day 55, 41 days after the evaluation, we listed the records that the reported figure depends on, from the source data to the claim made about it, and looked for each one. The sources were the project's dated notes, scripts, manifests and result packages in the company's internal documentation repository. Its version history gives the time at which each file was first committed. On the same day we read the platform's own records for the dataset, the pipeline, its runs and its model version through a read-only database session, and computed the checksum of the checkpoint file. We also re-ran the checksum lists of two result packages, checked whether the scratch directories named in the notes still exist, and compared the platform's samples with the project's manifest on project storage.

Each link is rated on what was found.

- **Resolved.** A record identifies the item exactly and was written before the step that depends on it.
- **Partial.** A record exists, but it is inexact or incomplete, rests on an assumption that was not validated, or cannot be shown to precede that step.
- **Missing.** No record was found.

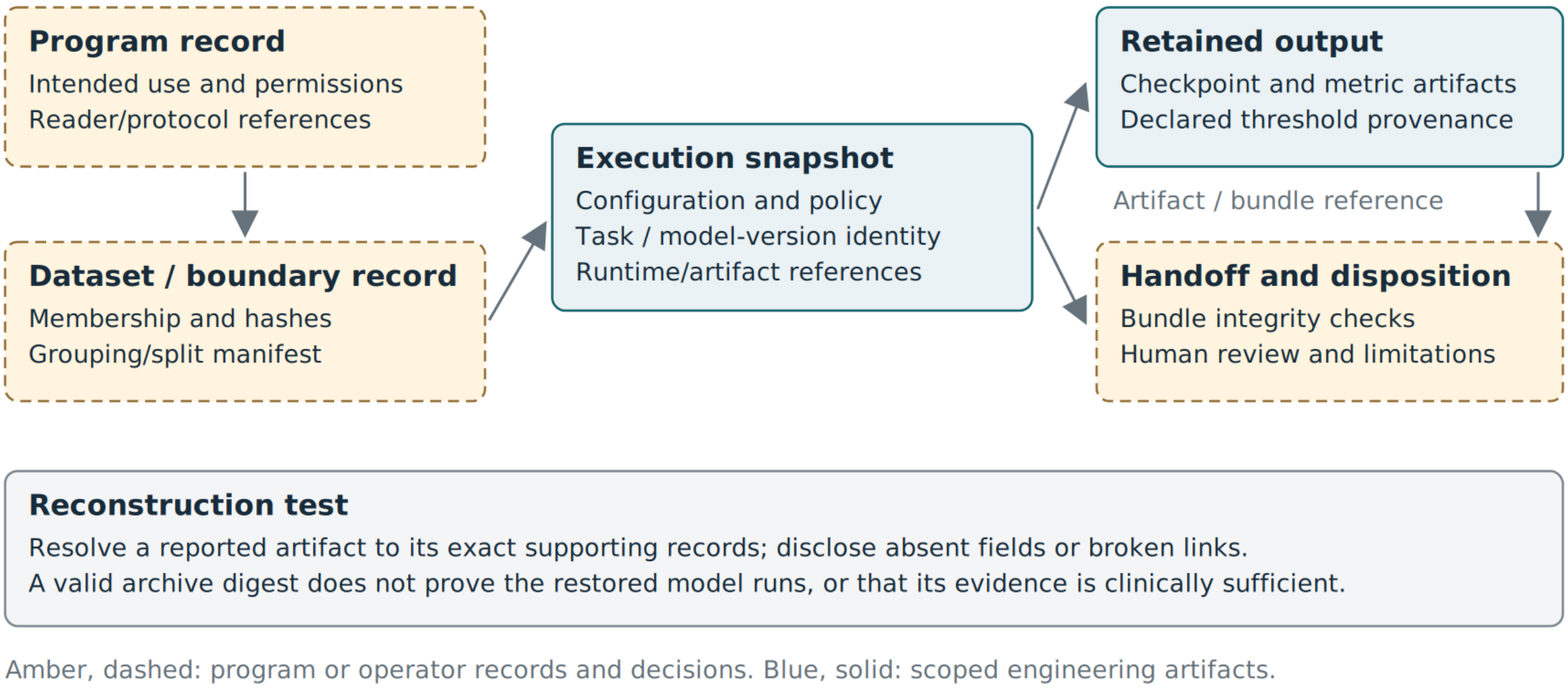

**Figure 3.** Proposed evidence links for reconstruction. Arrows run from a supporting record or artifact to the record that refers to it; the artifact or bundle reference connects retained output to handoff and review. Amber, dashed boxes are program or operator records and decisions; blue, solid boxes are scoped engineering evidence. The grey panel states the reconstruction test. The graph proposes reference relationships, not complete recovery, platform-native capture of every box or automatic approval. Missing links remain reportable gaps; a human-review box is not evidence of completed human review.

**Table 7.** Trace of the result. Each row is one record that the figures in Table 6 depend on. The principle of Section 4 that the row tests is given in parentheses.

| Link | Record found | Kept in | Written before the dependent step? | Rating |
| --- | --- | --- | --- | --- |
| 1. Source data and license (P1) | A dataset note naming the public record, its identifier and its license, with a digest of the downloaded archive | Project files | Yes. Committed on Day 0, before the registration used for training existed | Resolved |
| 2. Reference labels (P2) | The labels are the archive's folder names, registered on the platform as 0 and 1. All 5,371 agree with the project's manifest, and no sample has been modified since registration. How the images were first read is described only in the source publication | Platform; project files | Yes | Partial |
| 3. Patient grouping (P4) | No patient table is released. A project script inferred groups from file names and wrote them to a per-image manifest | Project files | Yes | Partial |
| 4. Test membership (P3, P4) | The rule: every retained image of the archive's test folder. The digest of the 618 sample identifiers recorded on Day 3 was matched on Days 13 and 14 and was reproduced by the platform's membership on Day 55. The 618 samples point at exactly the 618 test files of the project's manifest. The platform stores no content digest for these files; those are in the manifest, which sits on project storage outside the repository | Platform; project files | Yes | Resolved |
| 5. Training and validation membership (P3) | The 475 validation identifiers are listed in a committed file. The pipeline's stored configuration holds its own lists of 4,278 training and 475 validation identifiers, and their digests match the recorded ones and the dataset on Day 55. The validation set was carved in place from a locked training split, so the dataset itself has no sealed earlier state | Platform; project files | Yes | Resolved |

| Link | Record found | Kept in | Written before the dependent step? | Rating |
| --- | --- | --- | --- | --- |
| 6. Separation between splits (P4) | Project scripts found no inferred patient group, exact duplicate or near-duplicate pair spanning the splits, on Day 3 and again on Day 13 against the current memberships and all 5,371 source files | Project files | Yes | Resolved |
| 7. Earlier exposure of the test images (P4, P9) | An incident record and the first manifest show that an earlier registration of the same images had its test split evaluated without the required approval, and that 421, 116 and 81 of the 618 images sat in its training, validation and test splits. The project's own note asks for a prior-exposure assessment before any confirmatory claim. None was found | Project files | The history, yes. The assessment is absent | Partial |
| 8. Training configuration (P6) | Pipeline, run and model-version identifiers, the architecture, pretrained weights pinned by revision and digest with their non-commercial license, the training seed and the declared image transforms. The stored configuration also shows that the training run was set to defer evaluation and was denied the test split | Platform, copied to a project package on Day 9 | Created with the run, on Day 7 | Resolved |
| 9. Code revision (P6) | The validation replay names the ML revision it ran on. No project record names the revision that trained the model or the one that ran the test evaluation, and the platform's stored configuration and result name none | Not found | Not applicable | Missing |
| 10. Trained weights (P6) | The size and digest of the checkpoint file, matched before the validation rerun, before the test evaluation and again on Day 55 | Platform storage; digest in project files | Yes | Resolved |
| 11. Model selection (P6, P10) | Seven candidate checkpoints were rerun twice under one validation procedure with identical outputs and ranked by validation ROC AUC. The traced model ranked first; the intervals against ranks 2 to 6 include zero | Project files | Yes. Committed on Day 13, the day before the test evaluation | Resolved |
| 12. Operating threshold and calibration (P6, P9) | The checkpoint stores the validation-selected threshold, 0.3206, chosen by Youden's J statistic across 478 candidate cut points. It also stores its probability calibration: 5-fold stratified cross-fitted temperature scaling with a temperature of 0.4946, which lowered the validation negative log-likelihood from 0.0791 to 0.0488. It records no policy version. The threshold was fixed in the evaluation plan. A replay on Day 9 reproduced the temperature and both validation log-likelihood values but gave a threshold of 0.4304 against 0.3206 and different fold temperatures. The checkpoint keeps no ordered validation predictions from which the stored threshold or the fold values could be derived again | Platform; project files | The stored values, yes. The derivation of the threshold cannot be reconstructed | Partial |
| 13. Evaluation plan (P10, P11) | A plan dated Day 14 fixes the endpoints, the threshold rule, one evaluation per model, the stop conditions and a no-retry rule. It carries one same-day correction and one extension. The platform holds exactly one evaluation run for this model, as the plan requires | Project files | Cannot be shown. The plan and the results first appear in the same commit, on Day 15 | Partial |
| 14. Authority to open the test split (P10) | The plan states that the project owner gave an explicit instruction, and states its scope. The platform stores an authorization with the evaluation run: the account, the pipeline, the model version, the dataset and the time. The instruction itself is not retained, and the project record does not name the run | Platform; project files | Recorded with the run | Partial |

| Link | Record found | Kept in | Written before the dependent step? | Rating |
| --- | --- | --- | --- | --- |
| 15. What the evaluation executed (P6, P9) | The explicit test split was used with fallback disabled, and the whole-split ROC AUC was taken in place of a batch-averaged value that the platform also returns. The stored result names the test split and 618 samples. A later reconstruction found that the configured letterbox resize and normalization had not been applied at evaluation | Platform; project files | Found after the evaluation | Partial |
| 16. Per-image predictions (P11) | The platform keeps item-level results for 200 of the 618 samples. The project regenerated all 618 predictions from the same checkpoint and matched the aggregate figures exactly, then left the files in scratch storage that no longer exists | Platform, 200 of 618 | Not applicable | Partial |
| 17. Reported figures (P6) | Result files with a checksum list. The data files still match it, and the platform's stored result gives the same figures. The package's summary page no longer matches its checksum after a link-format edit on Day 16, which the version history shows | Platform; project files | Not applicable | Resolved |
| 18. Claim boundary (P10) | The project scope says research use only. The acceptance rule of Day 0 treats published figures as context. The plan calls the result a descriptive internal benchmark | Project files | Yes | Resolved |
| 19. Run history (P11) | The platform keeps both run records with their start and end times: training on Day 7, the evaluation on Day 14. Their events, 422 and 14 in number, have been pruned under the retention rule described in Section 7.2 | Platform, run records only | Recorded with the runs | Partial |

## 6.5 Handing the model off: export, restoration and deployment

On Day 55, the day of the trace, the traced model was taken through the rest of the lifecycle, on the platform as it stood that day (Appendix A gives the date and the revisions). The work was again done by an external AI agent on the project owner's instruction: export, restoration and prediction through the HTTP interface, and the deployment through the agent interface. No model was trained and the test split was not touched. Predictions were requested for the 475 validation images only.

**Table 8.** Steps of the handoff on Day 55.

| Step | What happened | Record left |
| --- | --- | --- |
| Export | A trained-model bundle of 621 megabytes was written in about a minute and a half | Archive digest, and a manifest that lists each checkpoint with its digest, equal to the recorded one |
| Download | The downloaded archive had the digest the platform reported | Digest computed independently |
| Restore with a wrong digest | A restore that stated a wrong archive digest was refused | Error naming the mismatch; nothing was created |
| Restore under a new name | A restore that asked for a new name was refused by its own verification, which compares the name with the source. The attempt left nothing behind | Error naming the failed check |
| Restore | The restore with the correct digest and the identifier of the source pipeline succeeded in about a minute | New pipeline and model version. Verification reported agreement of fields, identities, associations and checkpoint integrity. The restored model was loaded and gave an output of the expected shape, and its checkpoint has the digest of the original |
| Deploy | A deployment of the restored model was created and activated | Deployment bound to the restored model version and checkpoint stage. The predictor reported the threshold stored in the checkpoint, 0.3206 |

| Step | What happened | Record left |
| --- | --- | --- |
| Predict | After one test prediction, the 475 validation images were sent one by one. Of these, 472 were answered at once, with a median prediction latency of 0.03 seconds. Three timed out after ten seconds and succeeded when sent again | 479 execution records, each naming the model version and the checkpoint stage: 476 succeeded and 3 failed |
| Deactivate | The deployment was deactivated | Deployment record |

**The artifact arrived intact.** Every integrity check on the way passed, and two wrong requests were refused. The restored checkpoint is identical, byte for byte, to the one that was trained on Day 7.

**The deployed model did not decide as it had on validation.** We compared its answers on the 475 validation images with the project's recorded validation predictions for the same images, from the rerun of Day 13 (Table 9).

**Table 9.** The traced model on the 475 validation images: recorded validation run and deployed model.

| Measure | Recorded validation run | Deployed model, decisions as returned | Deployed model, stored threshold applied |
| --- | ---: | ---: | ---: |
| Pneumonia images missed, of 340 | 5 | 40 | 22 |
| Normal images flagged, of 135 | 1 | 1 | 2 |
| Sensitivity | 0.985 | 0.882 | 0.935 |
| Specificity | 0.993 | 0.993 | 0.985 |
| ROC AUC | 0.9995 | 0.9967 | 0.9967 |

Two things differ, and only the first is explained.

- **The threshold.** The prediction route returned every decision at the default cut of 0.5. The predictor reads the stored threshold from the checkpoint and reports it, but it applies a stored threshold only to checkpoints that carry a versioned threshold policy, and this checkpoint was made before such policies existed.
- **The probabilities.** The deployed model's probabilities differ from the recorded ones, with a rank correlation of 0.88. That points to the images being prepared differently at prediction than in the validation run. We have not isolated the cause.

**The restore proved the artifact, not the behavior.** P7 asks that a handoff be verified at the claimed scope. The restore's forward check confirms that the model loads and answers. A check that compared the deployed model's predictions with those made at validation would have caught this difference before the deployment was accepted, and remains a priority for live-platform future work (Section 8).

**What the bundle contains.** The exported pipeline record carries the sizes of the splits and no dataset identifier, sample list or file name. The checkpoint file inside the bundle still carries the dataset identifier and the names of all 5,371 image files, and the manifest carries one account email address. Section 7.2 lists this among the limits.

### 6.6 What the demonstration shows

**The retained identity, configuration and result records compared in the trace matched.** Forty-one days after the evaluation, the three membership digests were reproduced from the platform's current memberships. All 5,371 samples matched the project's manifest by path, size and label. The stored configuration still held the membership lists the run was configured with, the checkpoint had the recorded size and digest, and the stored result gave the reported figures. The platform held exactly one evaluation run for the traced model, with its authorization.

**The controls did their work.** The test split stayed locked from Day 3. The validation set was carved without changing the test membership. The training runs were denied the test split. The test split was then opened once, by an explicit request that left a stored authorization.

**Nine of the nineteen links are resolved, nine are partial and one is missing.** Eleven rest at least in part on a platform record, seven rest on project files alone, and one was found nowhere. The platform kept the identities: the dataset registration, the split lock, the memberships, the runs, the model version, the checkpoint, the stored threshold and the stored result. The project's own files kept the reasons: the origin and license of the data, patient grouping, the separation checks, the exposure history, model selection, the evaluation plan and the claim boundary. Section 7.4 discusses the partial and missing links.

**Two problems found during the project became controls in the platform.**

- On Days 1 and 2, the test split of a first registration was evaluated without the approval the project required. The cause was in the platform: one execution path did not re-check the instruction to defer evaluation. The path was repaired to refuse by default, and evaluation-only runs were given the stored authorization of Procedure 2. The project then replaced that registration with one that follows the archive's own test folder.
- On Days 14 and 15, an exact reconstruction of the evaluation found that two configured image transforms were declared for training and validation only, so the evaluation had run with a plain resize. The project reported this and did not rerun, because the split had already been opened. A contract for the splits a transform applies to was added to the ML service the next day and is part of the audited revision.

Neither problem can be read from Table 6. This is the case made in Section 1.1: where a failure is not visible in the report, the control has to sit in the system that produced the result.

**The historical handoff found a third problem, which remains open.** The model left the platform and came back intact, and every integrity check passed. Its decisions at deployment still differed from its decisions at validation (Table 9). The October audit did not establish a platform control covering that discrepancy. The later isolated BBBC038 result is not a version-bound retest of this classification path.

**The stored authorization names an account.** The work was driven through the agent interface under a single user account. The authorization stored with the evaluation run shows that the evaluation was requested deliberately, for exactly this pipeline, model version and dataset. The account record alone cannot distinguish a human decision from an agent action. Section 6.1 gives the author’s account of who performed each step. This matters whenever an agent does the work, and it is why P10 asks for human decisions to be retained as such.

## 6.7 A second research workflow: development-only nuclei segmentation

The next example extends the instrument question to segmentation. BBBC038v1 is a public collection of biological images with a separate mask for each nucleus.[67] Our research task used unions of those instance masks as foreground targets. It is semantic foreground segmentation on a 256 by 256 grid, not a replication of the competition's instance-segmentation endpoint. The scientific role here is to exercise MAEA with a different output type and assess whether retained development results and a selected artifact can be reconstructed and transferred.

**Use came before reconstruction.** During the October to early-November campaign, an external AI agent used MAEA to submit configured segmentation work, obtain platform pipeline/run/model-version identities and retain the resulting configurations and checkpoints. External research scripts subsequently produced per-image metric tables and a campaign comparison. MAEA supplied native execution and model records; the investigator's comparison, replay packages and later assessment packet were not platform-native automatic reporting. The retained summaries identify actual platform work, although the missing original response and approval bodies limit recovery of its exact chronology (Section 7.4).

The finite development grid used a UNet with a ResNet34 encoder, two learning-rate bases and the on/off subsets of seven optional augmentation factors. The registered development split had 470 training images, 100 validation images and no test images. The reported comparison reused those same validation images across the search. The closed grid contains 256 terminal dispositions: 255 completed, scored results and one consumed platform rejection before acceptance, without a replacement or retry. The rejection has no accepted run, model version or checkpoint.

**Table 10.** Chronology of the segmentation example. These calendar dates are separate from the Project Beacon Day 0 convention in Sections 6.1 to 6.6. Dates summarize retained records, not a recovered complete approval or execution timeline.

| Stage | Recorded timing | Work and retained evidence |
| --- | --- | --- |
| Research use | October to early November 2026; campaign-authority record dated 24 October | External-agent platform submissions, executed native configurations, run/model-version identities and checkpoints; external metric replay and result packaging. The authority record lists outstanding launch prerequisites (Section 7.4) |
| Closed comparison | Compiled 2 November 2026, UTC | All 256 dispositions reconciled; 255 development results ranked; the blocked cell remained unranked |
| Later reconstruction | Packet frozen 3 December 2026 | An independent AI fresh reader received a fixed packet and declared checkpoint references, reconstructed numerical results without training or inference, and assessed supporting links |
| Separate bounded handoff | 3 December 2026, after packet preparation and scoped pre-execution review | Isolated CPU exercise of native ML snapshot functions and selected development probes; original packet left unchanged |
| Outcome inspection | Completed by 5 December 2026 | Independent AI inspection of retained output artifacts, journal and receipts, without reloading a model |

For a detailed continuity assessment we selected the final development leader and its same-learning-rate zero-optional-factor control from the already closed comparison. Their per-image mean foreground Dice values were 0.9126 and 0.9071, respectively (exact stored values 0.9125923040681372 and 0.9070811906310804; Table 11 reproduces all 255 stored aggregates within a 1e-12 tolerance). These are descriptive development results (Section 7.4). The native checkpoint selector used batch-pooled foreground Dice, whereas the scientific ranking used the unweighted mean of per-image foreground metrics. Recovering a ranking is not independently proving the native best-epoch decision.

### 6.8 Later fresh-reader reconstruction

The reconstruction test began from a frozen investigator-assembled packet, not from a live-platform reconstruction command. The packet held 467 files, retained development tables, selected configurations, source bodies, comparison records and three fixed development image/reference probes. Two declared checkpoint references were admitted for byte-integrity checks. The independent AI reader did not obtain private operator explanations, train a model, load a checkpoint or perform inference. The assessment is independent of packet assembly within that boundary.

**Table 11.** Numerical reconstruction of the frozen segmentation evidence. Counts refer to retained development records, not independent patients, new evaluations or newly trained models.

| Item | Reconstructed outcome | Interpretation |
| --- | --- | --- |
| Finite grid | 256 dispositions: 255 completed/scored and one consumed rejection | All declared outcomes accounted for; not 256 successful models |
| Per-image arithmetic | 255 tables with 100 validation rows each: 25,500 rows and 102,000 metric ratios | Ratios reproduced from retained confusion counts; not a new pixel recount of every image |
| Aggregates and order | All 255 scored aggregates and all 255 ranks reproduced; maximum aggregate difference 3.3306690738754696e-16 against tolerance 1e-12 | Agreement with the stored development comparison, not independent validation |
| Pixel-derived checks | Six retained prediction/truth pairs, three for each selected result, reproduced confusion counts | The remaining 97 of 100 image pairs per selected result were not available for independent pixel recounting |
| Evidence identity | Packet manifest and declared checkpoint bytes matched the frozen contract | Archive integrity alone does not prove model loading or historical training-runtime identity |

Evidence continuity was assessed against fourteen required links for each of the two selected results, giving 28 explicit assessments. They covered source and annotation derivation; development membership and mapping; approved/planned recipe and pre-execution authority; actually executed recipe and transforms; accepted run/model identity; selected checkpoint; producing runtime; checkpoint selection versus reported metric; per-image metrics; full comparison; decisions and approvals; failures and interventions; native versus investigator evidence; and executable handoff information. A link was recovered when the required evidence was available at the defined scope, partial when evidence was incomplete or its historical binding unresolved, and missing when the packet supplied no qualifying evidence.

**Table 12.** Descriptive evidence-link recovery from the frozen packet. Recovered, partial and missing are packet-specific dispositions, not validated completeness scores or grades of the whole platform.

| Evidence boundary | Recovered | Partial | Missing | Required assessments |
| --- | ---: | ---: | ---: | ---: |
| Combined packet and declared checkpoint evidence | 10 | 18 | 0 | 28 |
| Native-origin evidence only | 4 | 16 | 8 | 28 |

Native-origin evidence admits platform configurations, checkpoint metadata and native reports, but excludes investigator replay/comparison, chat-derived authority and automated coordinator records as proof of native platform behavior. If a recovered link is assigned one point and a partial link half a point, the descriptive totals are 19 of 28 combined and 12 of 28 native-only. The weighting is an explicit reporting convention, not a validated instrument. Neither it nor the historical nineteen-link Beacon trace is a calibrated cross-project score.

The reader recovered the development arithmetic and order while preserving gaps in membership mapping, approval chronology, producing-runtime provenance and full pixel artifacts (Section 7.4). A missing record in this deliberately bounded packet is not proof that it is absent everywhere in MAEA or the wider campaign archive. Conversely, a later successful operator exercise cannot retroactively make this frozen packet complete.

## 6.9 A separate isolated artifact handoff

After reconstruction, a separately admitted CPU exercise used the selected leader's Best checkpoint and three predetermined development inputs. The inputs were the first three lexicographically sorted source identifiers in the retained validation table, fixed before any new forward. The source and restored candidates used the same pinned exercise environment, ordered background/nucleus output channels and native 256 by 256 grid. Historical references held foreground probabilities and masks, not raw logits.

The exercise invoked native ML-library snapshot export/import functions with an investigator-authored, datasetless source envelope and source-extracted sanitization. Empty task results were an explicit omission, not fetched backend results. The restored identity was an ephemeral filesystem context, not a persisted backend model. Thus native-library execution is a substantive artifact-transfer result inside that isolated boundary; Section 7.4 lists the live-platform steps it leaves out.

**Table 13.** Separate outcomes of the isolated segmentation handoff and its independent AI inspection.

| Evidence lane | Observed result | Boundary |
| --- | --- | --- |
| Exported artifact | Native snapshot archive and checkpoint identities retained and independently checked, including all six archive members | Byte integrity does not establish historical producing-runtime completeness |
| Strict restore | Runtime reports strict loading of both Best and Final stages, with synthetic outputs of shape 1 by 2 by 256 by 256; independently checked archive bytes agree with stage receipts | Independent inspection did not deserialize or reload either model; Final did not receive the three-probe behavioral comparison |
| Fresh Best-checkpoint behavior | For all three predetermined development inputs, source/restored preprocessing, raw logits, foreground probabilities, masks and decoded outputs were exactly equal | A small fixed probe set in one version-bound CPU environment, not a general restoration guarantee |
| Historical Best-checkpoint behavior | Foreground probabilities matched exactly and masks had zero disagreement pixels on the same three native-grid inputs | Historical raw logits were unavailable, so no historical-logit parity is claimed |
| Spatial rendering | Runtime assertion checked nearest-neighbor mask/palette/blend rendering; independent inspection confirmed source/restored overlay-pixel equality | The reviewer did not independently reconstruct the formula or rasterize polygons. Rendering agreement is not original-resolution accuracy or a validated inverse transform; filtered/simplified polygons are lossy |
| Forward accounting | Eight matched forward intents and returns: two synthetic strict-stage checks and six real development predictions, three source and three restored | Journaled instrumented calls, not process-wide tracing |
| Resource receipts | Launcher reports exit 0, no timeout/retry and 53.610 seconds; retention reservation totals 1,687,850,165 bytes below a 2 GiB ceiling | Runtime/accounting receipts, not continuous peak-storage, CPU or RAM telemetry; the retained host mount has no separate quota |

Raw logits in the fresh comparison were captured directly, separately from the native segmentation output field that contains probabilities. Exact source/restored agreement therefore does not depend on attempting to invert probabilities into logits. Independent inspection checked retained array shapes, finiteness, byte equality, masks and decoded outputs; strict loading itself remains a runtime-reported observation. The handoff added evidence for the selected Best checkpoint only and did not demonstrate an executable handoff for the control result or generic classification restoration.

### 6.10 What the two workflows enable

Together the examples show how MAEA can provide an engineering substrate for agent-assisted research while supporting questions that a model score alone cannot answer. The historical classification workflow exposed a gap between artifact integrity and deployed decisions. The segmentation workflow made a later reader's recovery task explicit, reproduced a large retained development comparison and then checked selected source/restored behavior in isolation. The investigator-authored reconstruction and handoff work complements platform records.

The outcomes are complementary, not interchangeable; Table 14 sets out the boundary of each. The practical benefit demonstrated is the availability of concrete records and artifacts for reconstruction and bounded transfer. Whether this design reduces effort, cost or errors relative to another workflow remains a question for prospective evaluation.

## 7. Discussion and limitations

### 7.1 What the evidence supports

The dated audit and the two research examples support a platform-purpose argument with distinct evidence lanes.

- **A connected engineering environment.** The October source audit describes records for datasets, splits, configurations, runs, model versions, threshold policies and exports, with scoped controls for split locks, plan confirmation and evaluation authorization.
- **Recorded external-agent use.** The October baseline includes seventeen historically demonstrated capabilities from the classification workflow. The later closed segmentation campaign supplies separate task-specific use and retained development evidence.
- **Recoverable technical context.** The historical trace matched retained platform identities, configurations and results to project records, while resolving nine of nineteen links. The independent segmentation reader reconstructed all 255 retained numerical results and ranks, with supporting links explicitly classified as recovered, partial or missing.
- **Handoff that can be examined rather than assumed.** Beacon preserved checkpoint identity through live restoration/deployment but changed behavior. The separate segmentation exercise preserved selected Best-checkpoint behavior on three development inputs within an isolated native-library boundary. Neither result stands in for the other.
- **A practical basis for future evidence tooling.** These records make concrete reconstruction questions and version-bound behavior checks possible. Moving investigator-authored assembly into dependable platform workflows, and measuring its benefit, remain development and evaluation opportunities.

Table 14 states once, for each line of evidence, what it supports and what it does not. Sections 5, 6 and 7.4 give the detail behind each row.

**Table 14.** Claim boundary of each line of evidence in this paper.

| Line of evidence | Where | What it supports | What it does not support |
| --- | --- | --- | --- |
| October 2026 capability audit | Section 5; Appendix B | At the audited revisions, 48 of 57 capabilities were implemented in full or part, and 17 had been used in recorded work | Independent certification, a current product inventory, or the absence of anything outside what was searched |

| Line of evidence | Where | What it supports | What it does not support |
| --- | --- | --- | --- |
| Classification research use | Sections 6.1 to 6.3 | An external agent took a public dataset from registration to one authorized test evaluation per model, under locked splits. The traced model reached a ROC AUC of 97.6% as a descriptive benchmark | Clinical performance, a confirmatory result, or a replication of the published protocol |
| Trace after 41 days | Section 6.4 | Nine of nineteen links were resolved, and the platform's identities, configurations and results matched the project's records | Complete recovery (nine links were partial and one was missing) or an independent review |
| Live handoff | Section 6.5 | Export and verified restore kept the checkpoint identical byte for byte, the deployment was bound to the restored checkpoint, and two wrong requests were refused | The same behavior after deployment: decisions and probabilities differed from validation, and the cause of the probability difference is open |
| Segmentation campaign | Section 6.7 | External-agent development use on a second task type, with all 256 dispositions accounted for and 255 scored results | Generalization, a held-out test result, or the competition's instance-segmentation endpoint |
| Fresh-reader reconstruction | Section 6.8 | An independent AI reader reproduced all 255 aggregates and ranks from a frozen packet and classified 28 evidence links | Complete evidence continuity, pixel recounts beyond three image pairs for each selected result, or human scientific review |
| Isolated roundtrip | Section 6.9 | Source and restored outputs of the selected checkpoint agreed exactly on three predetermined inputs | A handoff on the live platform, restoration of other checkpoints or model types, or a repair of the classification mismatch |
| All lines together | Sections 6 and 7 | Recorded research use, bounded reconstruction and task-specific artifact transfer | Clinical validation, regulatory compliance, or a measured effect on effort, cost or errors |

## 7.2 What is partial or not yet built

MAEA is a work in progress. Table 15 preserves, area by area, what the October audit and historical classification demonstration found to be partial and what they did not find. Nine capabilities were labeled not yet built in that baseline. Later study-specific work is reported separately, not used to silently update those labels.

**Table 15.** Limits found in the October 2026 implementation audit and historical classification demonstration, by area. This is not a refreshed December product inventory.

| Area | Partial at the audit | Not yet built |
| --- | --- | --- |
| Intake and access (5.2) | Digests of uploaded files can be empty and are not refreshed when a file is replaced. Samples registered by reference carry no content digest, so their identity rests on path, size and modification time, and the duplicate summary does not cover them. API keys are bound to a user with no narrower scope, and mutation checks vary by route. Where no run credential applies, the ML service uses a user token with a default lifetime of twelve hours. Registration by reference depends on configuration flags, storage roots and backend-profile policy | A structured record of origin, legal basis and permitted uses for each sample (C05) |
| Annotation and review (5.2) | The annotation editor uses a general update path that does not validate geometry. Assistive annotation depends on configured services. The machine-made marker is absent on assistive polygons and can be lost on a manual save. Reviewer-correction records refer to samples by free-text identifiers, take a fixed model-version string and fall back to placeholder predictions when none are stored | An expert-label guideline with a recorded version, reading design and adjudication history (C10) |
| Datasets and splits (5.3) | Derived datasets reuse sample objects that can still change. A lock covers reassignment and removal paths but not every operation: sample deletion does not consult it, merging ignores it and prefers training when a sample sits in different splits, and slice extraction creates samples with no link to their parent volume. A lock does not itself prevent the reading of a holdout. The filename-stem utility writes files, not stored memberships, and does not validate that groups are independent patients. Quality summaries do not remove near-duplicates or de-identify | Sealed dataset versions (C13). Splitting by validated patient, specimen or site keys (C17) |

| Area | Partial at the audit | Not yet built |
| --- | --- | --- |
| Agents and runs (5.4) | An unapproved draft that has not been compiled is overwritten in place. Approval is a flag with no approver or time. Plan confirmation applies where a plan resolution exists. Run events are pruned seven days after a run ends by default, while the run record is kept. Restoring random-number state is limited to particular imaging continuation policies. Some stored fields can be empty or reconciled later, and a baseline may be reconstructed after the fact. A stored authorization names an account, not a person's decision. Preflight and approval are technical steps, not clinical signatures | None |
| Thresholds (5.5) | Policies and calibration cover supported model families only. The stability analysis and the calibration work on samples and give no patient-grouped uncertainty. A checkpoint made before versioned policies is treated as historical: its stored threshold is reported but not applied at prediction, as Section 6.5 found | None |
| Export and documentation (5.6) | Removal of dataset references reaches the exported pipeline record but not the model files: a checkpoint stores its run configuration, including the dataset section, and the bundle records the source owner's account email. In the bundle of Section 6.5 the checkpoint carried the dataset identifier and all 5,371 file names. There is no protection against model memorization. The dedicated bundle requires exactly one completed model version, numbered v1. The October baseline demonstrated strict live restoration on the historical classification checkpoint; its forward check confirmed that the model answered, not that it answered as at validation. The later native-library segmentation exercise (Section 6.9) adds scoped artifact and behavior evidence without a new live-route or general classification-restoration assessment. A restore that asks for a new name fails its own verification. General import does not require the strict path. Model-card generation does not refuse when evidence is missing | A structured intended-use record (C35). Automatic assembly of regulatory documentation (C45) |
| Deployment and monitoring (5.7) | Empty or legacy fields and routed updates mean that attribution is not fixed for every execution. Explanations cover particular model families. Telemetry and health checks have not been exercised on a running deployment beyond a liveness check. For the handed-off model the prediction route did not reproduce the validation-time predictions (Section 6.5), and three of 479 prediction requests timed out. Uploaded images are kept as media files. The execution import counts skipped executions per reason but caps the stored examples | Clinically validated explanation at the point of use (C39). Drift control against a recorded baseline (C42). An enforced change plan (C44) |
| Interfaces (5.8) | Geometry sampling differs between code paths. The web interface requests general snapshots only, so the dedicated bundle and the strict restore are reached through the HTTP interface. The web interface was read in source and not observed in a browser | None |

Two further limits cut across areas. In the imaging trainer, a request for a split that is absent from the dataset configuration falls back to the training split, so a run configured without validation data can report validation metrics computed on training data. And the facts closest to legal authority and clinical linkage, namely permission, reference standard and patient grouping, are still carried by people and external files.

Beyond the nine catalogued capabilities labeled not yet built in Table 15, the audit also found no subgroup-performance or fairness reports (P5) and no general change history across platform records (P11).

## 7.3 What a platform cannot supply

The architecture produces technical artifacts and pointers. It does not determine whether a device meets its legal and clinical requirements; those responsibilities remain with the manufacturer and the relevant assessment bodies. Technical summaries do not establish clinical-evaluation adequacy.[2][6][7] They also do not establish authority to use the underlying data, which depends on consent, contract and data-protection sources outside the device frameworks cited here. Versioned configurations do not supply the contents and authorization of a PCCP.[4]

A declared group says which material is assigned together. It does not show that different groups are independent patients, specimens or slides, and more seeds cannot add missing clinical linkage. Expert-read labels do not supply outcome truth.[3][14] Coverage and fairness analysis depend on attributes, intended use and a suitable design; class counts and metadata filters are not enough, and the platform cannot infer missing demographic or site information.[11][12]

### 7.4 Limits of the audit and of the demonstration

- **Authorship and assessment.** ModAstera developed MAEA. The October maturity labels have not been independently certified. The historical baseline labels remain tied to that audit. Later fresh-reader reconstruction and outcome inspection were independent AI assessments within fixed evidence boundaries, not human clinical, regulatory or ML-engineering signoff.
- **Absence claims.** The first audit searched three model files for the missing schemas and missed two capabilities that lived elsewhere. The searches were repeated across every backend application, the ML service and the frontend on 12 October 2026. A "not yet built" statement is still bounded by what was searched.
- **Versions.** The project ran from Day 0 to Day 15 on earlier revisions than the audited ones, and no record names the code revision that trained or evaluated the traced model. The handoff on Day 55 ran on recorded revisions: the ML service at the audited revision, and the backend four commits after it with two locally modified files. Whether the two platform changes of Section 6.6 would have prevented the problems they followed was not tested.
- **Coverage of real use.** The historical classification example reaches live deployment and prediction for one model, with a mismatch. The later segmentation campaign adds development research use and one isolated Best-checkpoint handoff. This manuscript does not demonstrate longitudinal monitoring, reviewer corrections, execution import or a built-in-agent project. Those evidence limits do not establish the current absence of product support.
- **Prediction parity.** The difference between deployed and validation-time predictions in Table 9 is reported, not resolved. The comparison is against the validation rerun of Day 13, which used an earlier revision of the ML service, and the cause of the difference in probabilities has not been isolated. Until it is, the behavior of the deployed model cannot be assumed to be the behavior that Table 6 reports.
- **Database constraints.** The read of the platform confirmed records. It did not check the database constraints behind them.
- **What the trace could not recover.** The per-image predictions for all 618 images and the raw platform responses had been left in temporary storage and are gone. The platform keeps item-level results for 200 samples, and the events of both runs have been pruned. The intervals in Table 6 can therefore not be recomputed from retained files.
- **Order.** The evaluation plan and the results entered the version history together, so the repository cannot show that the plan came first. The plan also records a correction made on the day of the evaluation.
- **One stored value.** The threshold behind the sensitivity and specificity in Table 6 is the one stored in the checkpoint. A replay by the project on Day 9 could not reproduce it. The project recorded that and excluded the model from one ranking until the candidates had been rerun under a single procedure. The ROC AUC does not depend on the threshold.

• **Earlier exposure.** The test images had been members of the first registration, whose test split was evaluated without approval. The assessment that the project's own note asks for before any confirmatory claim was not found, so the result is a descriptive benchmark.

• **The data.** Patient grouping was inferred from file names, and the labels are used as distributed. The intervals in Table 6 are image-level and were not planned in advance, so they may be too narrow where one patient contributed several images.

• **Not a replication.** Table 6 places two protocols side by side. The published figures were read from a review and not from the article itself (Appendix A).

• **Selection of examples.** The public dataset and extensive project records motivated the selection of the historical classification result. The segmentation reconstruction selected the already ranked development leader and same-learning-rate control; the handoff selected the leader and three predetermined inputs. These are purposeful cases, not a representative sample of projects or a validated completeness benchmark.

• **Historical trace independence.** The Beacon trace was done by the platform's developers with AI assistance, from records partly written by AI agents under the project owner's direction. The platform records were read once, on Day 55, through direct database access. The later independent AI packet assessments have different, explicitly bounded methods; they do not turn the earlier trace into an independent review.

• **Who did what.** The platform attributes every action on the traced pipeline to one account. MAEA's built-in agent was not used for this result, so its tool-execution and configuration-version records do not exist for it.

• **No controlled comparison.** The paper measures no change in development effort, leakage frequency, evidence completeness, clinical performance or regulatory outcome, and it does not compare work with and without an agent.

• **Segmentation evidence continuity.** The frozen packet does not supply a full source-ID-to-platform membership mapping or full source-ID training membership. Exact historical approval/plan bodies, original acceptance and rejection responses, intervention history and the finalized canonical handoff pointer are incomplete or absent. Claimed planned-payload digests do not reproduce from the supplied canonical payloads, and the absent original serialization/hash-producer context leaves that binding unresolved. These are disclosure gaps, not permission to rewrite historical hashes.

• **Authority is not inferred from execution.** The retained campaign-authority record included outstanding launch prerequisites. An automated coordinator completion acknowledgement is not the project owner's approval; later review authority does not prove historical prerequisites were fulfilled. Technical plan confirmation and AI pre-execution clearance are not human scientific acceptance.

• **Producing runtime and selection.** Replay fingerprints and supplied source identities do not independently establish the original training environment or third-party dependency closure. The retained seed does not imply deterministic training, and the pretrained initialization revision was unpinned in the selected segmentation records. Full native epoch-by-epoch selector traces were not supplied, so best-epoch optimality was not re-proved.

• **Development arithmetic versus pixel evidence.** All 255 retained development tables were arithmetically reconstructed, but only three of each selected result's 100 prediction/truth pairs were available for pixel recounting. The reused validation set and selected development optimum do not support confirmatory model superiority, estimates of augmentation efficacy or generalization. The semantic foreground task does not establish instance-segmentation challenge performance.

- **Isolated roundtrip versus live handoff.** The new handoff used investigator-authored envelopes with empty result omissions and native ML functions, not a live backend/API/database/profile/queue/serving workflow. Strict Best/Final loading is runtime-reported and artifact-checked; the three-probe parity result concerns Best only. Historical raw logits are absent. An authenticated end-to-end run on a clean live platform was not performed for this paper.
- **Untested breadth.** A built-in-agent BloodMNIST multiclass workflow and restoration acceptance for generic binary and single-label multiclass models were not demonstrated. The isolated segmentation result neither establishes nor disproves those broader capabilities. Future work must assess their supported model contracts and runtime behavior before such claims are made.
- **Spatial and resource scope.** Overlay equality is rendering evidence, not original-resolution accuracy, a validated inverse transform or lossless polygon encoding. Runtime receipts and storage reservation arithmetic are not continuous resource telemetry or independent kernel-level access audits.

### 7.5 Costs and residual risk

Structured capture imposes work, and centralizing records creates dependence on a platform. Retention policy, recoverable exports and external verification should therefore be explicit. Existing tracking, versioning and provenance standards offer integration routes.[18][19][20] Generated prose can also make an incomplete record look finished; a model card produced by fallback needs its sources and gaps reviewed.

## 8. Conclusion and future opportunities

MAEA brings medical AI engineering controls and records into the environment where people and agents develop models. Evidence continuity and its reconstruction test make that purpose assessable. Eleven guidance-linked principles, a two-axis maturity/evidence method, a dated capability audit and recorded research demonstrations provide the paper's five contributions. In the October baseline, 48 of 57 capabilities were implemented in full or part and seventeen were historically demonstrated.

The examples show both the utility of connected records and the need to ask what each check establishes. An external agent used MAEA to obtain a descriptive classification benchmark; forty-one days later retained platform records matched the project context, while the trace exposed incomplete supporting links. A live handoff preserved checkpoint bytes but not validation-time behavior. Later segmentation work yielded a closed development comparison whose 255 scored results and 256 dispositions could be reconstructed from retained evidence. A separate isolated native-library roundtrip preserved selected Best-checkpoint behavior exactly on three predetermined development inputs, without closing the historical mismatch or establishing live-platform parity. These are concrete early outcomes for an engineering instrument, not clinical validation or measured causal gains.

MAEA remains a work in progress. The evidence points to useful next steps:

- Version-bound parity checks at live handoff, including a retest of the historical classification path and explicit handling of older threshold policies.
- Demonstrations of built-in-agent multiclass use, generic binary and multiclass restoration, and an authenticated end-to-end workflow on a clean live platform. These are future work, not commitments.

- Sealed dataset versions, validated grouping keys and structured records of permission, reference standard and intended use.
- Better retention of approvals, producing-runtime identity, source-to-platform membership and complete prediction artifacts, with investigator steps distinguished from platform-enforced capture.
- Monitoring against a recorded baseline, machine-checked change plans and regulatory-document assembly from retained engineering records.
- Prospective comparison of reconstruction quality, effort and errors against clear baseline workflows, with independent human assessment.

Coupling a capable agentic harness to these controls is a promising route to accountable medical AI research. The present contribution is the platform and the inspectable work it enabled; the magnitude of its benefit and its suitability for any clinical or regulatory purpose still require their own evidence.

# Appendix A. Verification notes and availability

**Audited revisions.** The audit read three internal repositories on 7 October 2026, at revisions `6983297` of the backend, `673b01e` of the ML service and `63481c4` of the web interface. Statements were corrected after a second reading on 12 October, and capabilities found in that reading were added on 13 October. The revisions are untagged commits on a development branch.

**Components.** This paper names components and does not cite files. The audited components are sample intake and digests; access control, API keys and the run-scoped credential; annotation storage, mutation and exchange; reviewer corrections; dataset preparation and lineage; split assignment, locking and carving; the built-in agent's tool registry with its execution and configuration-version records; the agent adapter; plan resolution and confirmation; run, event and model-version records; evaluation authorization; threshold policy and calibration; the predictor's threshold resolution; trained-model bundles, strict restore and migration receipts; model-card generation; deployments and usage records; health monitoring and alerts; deployment-execution import; and the split-scope contract for image transforms. Exact locators are retained in the internal evidence package.

**Procedures.** Procedures 1 and 2 were written from the audited backend revision and checked against it on 13 October 2026.

**Automated tests.** The platform's internal test suites were run against the audited revisions on 13 October 2026, and the results are kept in the internal evidence package.

**Project days.** Days in Sections 6.1 to 6.6 are counted from Project Beacon Day 0, 19 August 2026, when the public archive was downloaded. The test evaluation on Day 14 was on 2 September 2026, and the trace and handoff on Day 55 were on 13 October 2026.

**Platform records.** The platform's records for the traced dataset, pipeline, runs and model version were read on 13 October 2026, Day 55 of Section 6, through a read-only database session, and the checkpoint file was hashed. The project records behind each row of Table 7 are listed, with the time each was first committed, in the internal evidence package.

**Handoff run.** The handoff of Section 6.5 was run on 13 October 2026, Day 55 of Section 6, with the backend at revision `711db05` plus two locally modified files, whose difference is recorded by digest, and the ML service at `673b01e`, the audited revision. Requests, responses and the per-image comparison are retained in the internal evidence package.

**Source and data availability.** MAEA's implementation is proprietary and is not released with this paper. The historical classification dataset has a public source record.[60] BBBC038v1 has a public dataset description and dataset-level CC0 statement.[67] That statement does not license MAEA's implementation, analysis code, pretrained initialization or model checkpoints, and it is not a blanket determination of every redistribution or downstream-use right. The primary-page check does not independently verify downloaded archives or labels. This manuscript reports aggregate research and instrument outcomes; it releases no patient-level records or per-image predictions and contains no collaborator data or findings. Internal retention of study artifacts and evidence is distinct from public availability or permission to redistribute. No code, checkpoint or internal evidence is released with this paper.

**Reference access.** Legal claims rest on selected official provisions checked in October 2026 and were not rechecked for this version, with one exception: the statement about the pending proposal in Section 2.1 reflects the European Parliament's procedure file as read on 11 December 2026. FDA status statements use official landing pages. The PCCP issue dates were read from the cover of the guidance document on 12 October 2026, and three passages on test data were read on 13 October 2026. No full read of either FDA guidance body is asserted. Metadata checks establish identity, not claim support. References 46 and 50 were read as abstracts only, and reference 34 as the author manuscript. Standards 36 to 39 are cited from catalogue abstracts for their scope; their full texts were not read. References 43 to 45 were read in English translation. Reference 59 was read as its abstract and index record only, because the publisher's pages refused automated retrieval on 13 October 2026. The published figures in Table 6 are therefore given as reference 61 reports them and were not checked against the article itself. Reference 60 was read as its registry record and landing page. References 63, 64 and 66 were read as abstracts only, reference 65 as open-access full text, and reference 62 as the official specification page at the version stated in the reference.

CLAIM items 14 (method used to obtain the reference standard) and 15 (rationale and limitations) were first checked on 7 October 2026 on the web edition of the 2026 explanation-and-elaboration article. That edition reproduces the 2024 item text by permission and adds explanation and examples.[26] On 12 October 2026 the same items were read in the open-access full text of the 2024 article, which is the source cited for the checklist content.[14] Dated captures are retained in the internal evidence package.

**Segmentation assessment provenance.** Sections 6.7 to 6.9 report retained study methods and results, not a new execution. The internal evidence package preserves the frozen reconstruction contract, manifest, fresh-reader assessment, separate execution summary and hash-bound independent outcome inspection. They distinguish actual platform-origin configuration/checkpoint evidence from external-agent and investigator records. Source code and exact private implementation locators remain internal. No original dataset or checkpoint access, new inference, model import or product change was performed for this paper.

### A.1 Declarations

- **Authorship.** Joshua Owoyemi is the sole author and takes full responsibility for the content of this paper.
- **Funding.** This work received no external funding. It was funded by ModAstera Inc.
- **Competing interests.** ModAstera Inc. develops MAEA and may benefit commercially from its use. The author is the founder and chief executive of ModAstera Inc. and holds shares in it.

- **Ethics.** This work used only public, de-identified datasets: the pediatric chest-radiograph dataset[60] and BBBC038v1.[67] No new data were collected from human subjects, so no ethics review was sought.
- **Reference standard.** Labels were used as distributed with each dataset. For BBBC038v1, unions of the distributed instance masks served as foreground targets (Section 6.7).
- **Data and code availability.** Both datasets are public at the sources cited. MAEA's implementation, the analysis code, model checkpoints and the internal evidence package are proprietary and are not released.
- **Registration.** The demonstrations were not prospectively registered.
- **Report number and license.** This paper is ModAstera Technical Report MA-TR-2026-001. It is distributed under the Creative Commons Attribution 4.0 International license (CC BY 4.0).
- **Use of AI tools.** Generative AI tools, including Anthropic's Claude, were used to draft and revise the text, check citations against retained sources, render the manuscript and carry out independent AI reviews, including the fresh-reader reconstruction of Section 6.8. External AI agents also carried out the demonstration work through MAEA, as Sections 6.1 and 6.7 describe. The author reviewed the content and takes full responsibility for it.

# Appendix B. Capability matrix

Table B1 preserves the 57-capability October 2026 audit baseline. Every capability was read in source at that audited revision. The labels are historical, not refreshed December implementation/absence claims, and BBBC038 observations do not change their totals. "Principle" names the principles of Section 4 that each capability chiefly serves. "Evidence" uses the labels of Table 2. "Shown in" gives the place in Sections 6.1 to 6.6 where a historically demonstrated capability left its record.

**Table B1.** October 2026 capability matrix, preserved baseline.

| Identifier | Capability | Section | Principle | Maturity | Evidence | Shown in |
| --- | --- | --- | --- | --- | --- | --- |
| C01 | Content hashing of file-backed samples | 5.2 | P1 | Partial | Described from source | |
| C02 | Typed intake and volume slices | 5.2 | P1 | Partial | Described from source | |
| C03 | Local-reference registration | 5.2 | P1 | Partial | Demonstrated | Table 5, Day 3; Table 7, rows 2 and 4 |
| C04 | Visibility, roles and API-key authentication | 5.2 | P1 | Partial | Demonstrated | Table 8 |
| C05 | Per-sample permission and origin record | 5.2 | P1 | Not yet built | Not applicable | |
| C06 | Annotation validation | 5.2 | P2 | Partial | Described from source | |
| C07 | Annotation query index | 5.2 | P2 | Implemented | Described from source | |
| C08 | Assistive annotation interfaces | 5.2 | P2 | Partial | Described from source | |
| C09 | Annotation import and export | 5.2 | P2 | Implemented | Described from source | |
| C10 | Expert-label guideline, reading design and adjudication | 5.2 | P2 | Not yet built | Not applicable | |
| C11 | Machine-origin annotation marker | 5.2 | P2 | Partial | Described from source | |
| C12 | Preparation lineage and reuse | 5.3 | P3 | Implemented | Described from source | |
| C13 | Sealed dataset versions | 5.3 | P3 | Not yet built | Not applicable | |
| C14 | Stored, seeded, class-stratified splits | 5.3 | P3, P4 | Implemented | Described from source | |
| C15 | Allocation that preserves assignments and reports conflicts | 5.3 | P4 | Implemented | Described from source | |
| C16 | Locked-split boundary | 5.3 | P4 | Partial | Demonstrated | Table 5, Day 3; Table 7, rows 4 and 5 |
| C17 | Validated clinical group-aware splitting | 5.3 | P4 | Not yet built | Not applicable | |
| C18 | Holdout and duplicate guard utility | 5.3 | P4 | Partial | Described from source | |
| C19 | Data-quality summaries | 5.3 | P5 | Implemented | Described from source | |

Table B1 (continued). October capability audit baseline.

| Identifier | Capability | Section | Principle | Maturity | Evidence | Shown in |
| --- | --- | --- | --- | --- | --- | --- |
| C20 | Composition queries | 5.3 | P5 | Partial | Described from source | |
| C21 | Reproducibility and interrupted continuation | 5.4 | P6 | Partial | Demonstrated | Table 7, row 8 |
| C22 | Ordered run events and single unfinished run | 5.4 | P6, P11 | Implemented | Demonstrated | Table 7, row 19 |
| C23 | Model-version records | 5.4 | P6 | Implemented | Demonstrated | Table 7, row 8 |
| C24 | Configuration preflight | 5.4 | P6 | Implemented | Described from source | |
| C25 | Agent proposal, approval and tool-execution records | 5.4 | P10, P11 | Implemented | Described from source | |
| C26 | Validation threshold provenance | 5.5 | P6, P9 | Implemented | Demonstrated | Table 7, row 12 |
| C27 | Threshold candidates and display cap | 5.5 | P9 | Implemented | Demonstrated | Table 7, row 12 (candidate sweep) |
| C28 | Threshold stability by bootstrap | 5.5 | P6 | Partial | Described from source | |
| C29 | Probability calibration | 5.5 | P6 | Partial | Demonstrated | Table 7, row 12 |
| C30 | Archive export and import integrity | 5.6 | P7, P11 | Partial | Demonstrated | Table 8, Export and Download |
| C31 | Dedicated trained-model bundle | 5.6 | P7 | Partial | Demonstrated | Table 8, Export |
| C32 | Strict restore with forward check | 5.6 | P7 | Partial | Demonstrated | Table 8, Restore rows |
| C33 | Migration receipts | 5.6 | P7 | Partial | Described from source | |
| C34 | Model-card generation | 5.6 | P7 | Partial | Described from source | |
| C35 | Structured intended-use record | 5.6 | P7, P10 | Not yet built | Not applicable | |
| C36 | Deployment execution attribution | 5.7 | P8 | Partial | Demonstrated | Table 8, Predict |
| C37 | Local tabular explanation | 5.7 | P7 | Partial | Described from source | |
| C38 | Image attribution artifacts | 5.7 | P7 | Partial | Described from source | |

Table B1 (continued). October capability audit baseline.

| Identifier | Capability | Section | Principle | Maturity | Evidence | Shown in |
| --- | --- | --- | --- | --- | --- | --- |
| C39 | Clinically validated explanation | 5.7 | P7 | Not yet built | Not applicable | |
| C40 | Operational telemetry, health checks and alerts | 5.7 | P8 | Implemented | Described from source | |
| C41 | Deployment-execution import | 5.7 | P8 | Implemented | Described from source | |
| C42 | Drift control against an evidence baseline | 5.7 | P8 | Not yet built | Not applicable | |
| C43 | Evaluation-resume authorization | 5.4 | P4, P10 | Implemented | Demonstrated | Table 5, Day 14; Table 7, row 14 |
| C44 | Enforced change plan | 5.7 | P8 | Not yet built | Not applicable | |
| C45 | Automatic regulatory dossier | 5.6 | P11 | Not yet built | Not applicable | |
| C46 | Measured source geometry | 5.8 | P9 | Implemented | Described from source | |
| C47 | Stable media artifact naming | 5.8 | P6 | Implemented | Described from source | |
| C48 | Frontend export and model-card surfaces | 5.8 | P7 | Implemented | Described from source | |
| C49 | Captured baseline and version differences | 5.4 | P6, P9 | Partial | Demonstrated | Table 7, row 8 |
| C50 | Detection threshold diagnostic | 5.5 | P9 | Implemented | Described from source | |
| C51 | Reviewer corrections on deployed-model outputs | 5.2 | P10 | Partial | Described from source | |
| C52 | Filename-stem grouping utility | 5.3 | P4 | Partial | Described from source | |
| C53 | Run-scoped service credential for the ML service | 5.2 | P1 | Implemented | Described from source | |
| C54 | Plan-fingerprint confirmation before a run | 5.4 | P10 | Implemented | Described from source | |
| C55 | Validation and one-way locking of prepared splits | 5.3 | P4 | Implemented | Demonstrated | Table 5, Day 3 |
| C56 | Agent tool interface through a local adapter | 5.4 | P10 | Partial | Demonstrated | Table 5; Section 6.1 |
| C57 | Stored operating point applied at inference | 5.5 | P6, P7 | Implemented | Described from source | |